\documentclass[sigconf,nonacm]{acmart}
\csname @ACM@balancefalse\endcsname
\usepackage{array}
\usepackage{booktabs}
\usepackage{float}
\usepackage{multirow}
\usepackage{xcolor}

\usepackage{tikz}
\usetikzlibrary{positioning,arrows.meta,calc}
\definecolor{ink}{HTML}{30394F}
\definecolor{bluepanel}{HTML}{1862A5}
\definecolor{plum}{HTML}{9B3D6E}
\renewcommand\footnotetextcopyrightpermission[1]{}
\newcommand{\HumanAuditHoles}{200}

\newcommand{\HumanAuditControls}{20}
\newcommand{\HumanAuditControlsANistExactCount}{8}

\newcommand{\auditvalue}[1]{\csname HumanAudit#1\endcsname}
\newcommand{\auditci}[1]{\ensuremath{\auditvalue{#1}\allowbreak\ [\auditvalue{#1Lo},\,\auditvalue{#1Hi}]}}
\usepackage{flushend}
\setcopyright{none}
\expandafter\def\csname supp@A\endcsname{app:scoring}
\expandafter\def\csname supp@B\endcsname{app:holes}
\expandafter\def\csname supp@D\endcsname{app:evidence}
\expandafter\def\csname supp@F\endcsname{app:claims}
\expandafter\def\csname supp@H\endcsname{app:claims}
\DeclareRobustCommand{\supp}[1]{Appendix~\ref{\csname supp@#1\endcsname}}
\newcommand{\availabilitynote}{}
\newcommand{\planEone}{Our preregistration}
\newcommand{\planEtwo}{}
\newcommand{\srcfile}[1]{}
\begin{document}
\raggedbottom
\captionsetup[table]{position=bottom,skip=4pt,belowskip=1pt}
\setlength{\intextsep}{8pt plus 2pt minus 1pt}
\setlength{\textfloatsep}{11pt plus 2pt minus 1pt}
\setlength{\dbltextfloatsep}{12pt plus 2pt minus 1pt}
\setlength{\dblfloatsep}{10pt plus 2pt minus 1pt}

\title[A Second Look at System One: What Reranking Benchmarks Miss]{A Second Look at System One:\texorpdfstring{\\}{ }What Reranking Benchmarks Miss}

\author{Michael Iannelli}
\orcid{0000-0002-5967-2026}
\affiliation{%
  \institution{Scrunch AI}
  \city{New York}
  \country{USA}}
\email{michael@scrunchai.com}

\author{Alan Ai}
\orcid{0009-0004-8467-1633}
\affiliation{%
  \institution{Scrunch AI}
  \city{New York}
  \country{USA}}
\email{alan.ai@scrunchai.com}
\renewcommand{\shortauthors}{Iannelli and Ai}

\begin{abstract}
Standard scoring gives no credit for unjudged passages. How much can this affect a comparison between retrieval systems? We reproduced the matched System One comparison at 8B. A dedicated reranker beat the decision model Kev on all ten collections. Across the eight we audited, Kev returned about 1.7 times as many unjudged passages in the top ten as the reranker.

A calibrated panel of two language models closed 51--58\% of the average gap, depending on the ranking prompt. A text-free placebo based on top-ten membership closed 76--82\%. Yet the panel better predicted both one author's grades and the grades that independent assessors later gave Touché passages. Neither was reliably closer to the change in the gap that those later judgments produced. When we hid official judgments to mimic the observed pattern of missing ones, the panel overshot the correction needed to restore the average gap by 2--4\% and the placebo by 38--41\%. The judges' uncalibrated grades came closest to the author's but overshot that correction most. Gains imputed from the author's audit left the reranker ahead on average, although for one wording the interval included zero.

How far a gap shrinks measures sensitivity to missing judgments. To assess the accuracy of a correction, we recommend testing grade prediction and recovery of known score differences separately. What we ask also matters. Asking the decision model Decider for ``needed'' rather than ``relevant'' evidence raised complete-chain recall on held-out MuSiQue questions from 58.7\% to 73.2\%.
\end{abstract}


\maketitle

\section{Introduction}

\begin{table*}[!t]
\centering\small
\setlength{\tabcolsep}{4pt}
\begin{tabular}{@{}>{\raggedright\arraybackslash}p{.21\textwidth}
                  >{\raggedright\arraybackslash}p{.29\textwidth}
                  >{\raggedright\arraybackslash}p{.44\textwidth}@{}}
\toprule
Question & Test & Finding \\
\midrule
How much does the gap shrink? & Fill unjudged passages with rankings fixed. & The panel closes 51\% and 58\% of Kev-8B's gaps (answers, relevant). The placebo closes 76\% and 82\%. \\
\addlinespace[2pt]
How accurately are individual grades predicted? & Compare with the author's grades and with later Touché judgments. & The panel beats the placebo on both. Of the three, uncalibrated grades rank first with the author and last on Touché. \\
\addlinespace[2pt]
How accurately is a known difference recovered? & Hide official judgments or add later ones. & On the primary masks the panel overshoots by 2--4\% and the placebo by 38--41\%. On Touché neither is reliably closer. \\
\midrule
How should we score a passage? & Rank by the most probable or the expected grade. & Expected grades improve within-query AUC by .047--.062. Breaking ties recovers nearly all of it. \\
\addlinespace[2pt]
What should we ask? & Ask for ``relevant'' or ``needed'' evidence. & ``Needed'' raises Decider's complete-chain recall@5 on held-out MuSiQue from 58.7\% to 73.2\%. \\
\bottomrule
\end{tabular}

\caption{\textbf{How evaluation choices affect reranker comparisons.}}
\label{tab:protocol}
\end{table*}

When two ranking systems are built on the same language model, how much of the difference in their scores depends on passages nobody judged? \citet{dinzinger2026s1} compared dedicated rerankers with System One decision models built on matched language models. We reproduced their comparison at 8B: a dedicated reranker beat the decision model Kev on all ten collections. On eight of them, we used two large language models (LLMs) to grade unjudged passages. After calibration, their grades closed about half the average gap. But how much of that change required reading the passages?

We tried a placebo. For each unjudged passage we looked up which systems had retrieved it in their top ten. We assigned it the average grade of judged passages in that collection with the same top-ten membership. The placebo closed more of the gap than the calibrated judges did.

Why would this work? Standard scoring gives an unjudged passage the same credit as one judged nonrelevant \citep{zobel1998reliable,buckley2004incomplete}. On those eight collections, Kev-8B returned about 1.7 times as many unjudged passages in its top ten as Qwen3-Reranker-8B. Even giving every such passage grade 1 favored Kev.

We chose this comparison because it holds the underlying language model fixed at each size. A reranker learns to put relevant passages first. A decision model learns to answer structured questions in a single pass. We can rank passages by asking whether each answers the query. The original study reported reranker wins below 27B and similar scores at 27B.

To interpret the result at 8B, we separate three questions.

\emph{How much does the gap shrink?} We calibrated the panel's grades against official judgments. When we asked Kev whether a passage answers the query, the panel closed 51\% of the gap. When we asked about relevance, it closed 58\%. The placebo closed 76\% and 82\%, respectively.

\emph{How accurately are individual grades predicted?} One author graded a sample of unjudged passages without seeing system identities. The panel predicted those grades more accurately than the placebo. The judges' uncalibrated grades came closest. On later independent judgments of Touché passages, the calibrated panel beat the placebo again and the uncalibrated grades did worst of the three.

\emph{How accurately is a known difference recovered?} When we added the later Touché judgments, neither the panel nor the placebo was reliably closer to the resulting change in the gap. We also hid official judgments for passages unique to either system's top ten, matching the observed counts of unjudged passages where possible. This gave us a known gap to recover. In our primary test, the calibrated panel came closest to restoring the original average gap. The placebo moved it too far toward Kev, and the uncalibrated judges overshot most.

How much a gap shrinks tells us how sensitive the comparison is to missing judgments. It does not tell us whether the correction is right.

Two further choices affect how a decision model ranks (Table~\ref{tab:protocol}). One is how to score a passage. Using the expected grade just to break ties recovered nearly all the AUC gain over ranking by the most probable grade. The other is what to ask. To find where a book's author was born, we may need a passage naming the author even if it says nothing about the birthplace. On held-out MuSiQue questions, asking Decider for ``needed'' instead of ``relevant'' evidence raised the share of questions with all supporting passages in the top five from 58.7\% to 73.2\%, 8.5 points ahead of the instructed reranker.

\section{Related Work}

Whether a test collection can fairly compare new systems depends in part on the depth of the pool \citep{zobel1998reliable,buckley2004incomplete,sakai2007bpref}. Reassessment preserved system order in the deep TREC-8 pools \citep{voorhees2022old}. But judgments can age \citep{parry2025variations}, and shallow pools can penalize systems that find new answers \citep{arabzadeh2021shallow,kochergin2026worselabels}. Reassessing the first TREC Deep Learning collection (DL19), for example, raised Rank1's score \citep{weller2025rank1}. Proposed remedies include fair sampling, score corrections and removing unjudged passages from ranked lists \citep{voorhees2018fair,lipani2015splitting,sakai2009biased}.

One can also ask an LLM to supply missing judgments \citep{upadhyay2024patch,abbasiantaeb2024holes}. LLM judgments reproduce system rankings on the TREC runs tested \citep{upadhyay2024umbrela,thomas2023llmpreferences}, though circularity and favoritism remain risks \citep{faggioli2023perspectives,clarke2024cantreplace,soboroff2024dont,dietz2025tropes}. Work on pooled judgments distinguishes the quality of individual labels from agreement on system rankings \citep{rahmani2024llmjudge,nelson2026pooled}. Rerankers and small classifiers have also served as judges \citep{meng2026rerankersjudges,gienapp2025topic,balog2025rankers}. For example, \citet{meng2026rerankersjudges} threshold reranker scores and measure agreement with binary NIST labels by Cohen's $\kappa$ and agreement between system rankings by Kendall's $\tau$. We ask how well a method that narrows a score gap predicts individual grades and recovers a known difference between systems.

The use of decision models for ranking follows work on pointwise yes/no \citep{zhuang2024yesno} and listwise prompting \citep{sun2023chatgpt}. Reasoning rerankers trade cost for accuracy \citep{weller2025rank1,zhuang2025rankr1}. \citet{ebrahimi2026jev} compare binary, graded and list-based Jev decisions across 14 datasets. \citet{gruber2026decisionrerank} compares Decider with commercial rerankers, while \citet{sharify2026blitz} adaptively select passages to compare. Two public comparisons favored Jev over Qwen3-Reranker-4B on average, with different systems and candidate lists \citep{belbati2026jev,christopoulos2026system}. Other work evaluates decision models in retrieval-augmented generation \citep{li2026system1rag} and distills generative rankers into them \citep{wu2026decisionrank}.

Prior work finds that distributions or token probabilities outperform discrete judgments \citep{wang2025judgmentdist,girrbach2025latent,zhuang2024yesno}. We compare the gain from changing how we read a fixed model output with the gain from decision training on a matched backbone. A related question is how well the scores are calibrated \citep{yan2022scale}. \citet{zhuang2026beyondranking} attribute Jev's Brier advantage to discrimination and also test Decider v1.1. We examine the Murphy resolution term for Decider v1.2.

\section{Setup}

\subsection{Decision model scores}
\label{sec:dm}

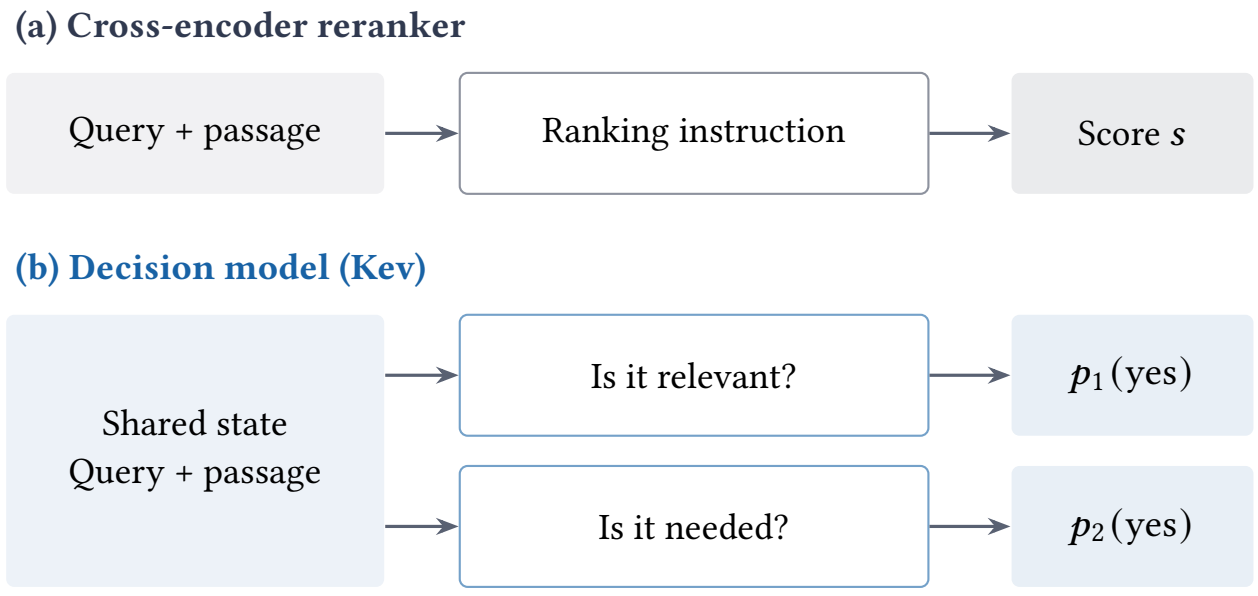
\begin{figure}[t]
\centering
\begin{tikzpicture}[x=1mm,y=1mm,font=\footnotesize,
  tile/.style={rounded corners=1.5pt,align=center,minimum height=8mm,inner sep=1pt},
  flow/.style={-{Stealth[length=1.5mm]},ink!80,semithick}]
\node[anchor=west,text=ink,font=\footnotesize\bfseries] at (0,0) {(a) Cross-encoder reranker};
\node[tile,fill=ink!7,minimum width=25mm] (a) at (13,-7) {Query + passage};
\node[tile,draw=ink!55,minimum width=31mm] (b) at (46,-7) {Ranking instruction};
\node[tile,fill=ink!10,minimum width=16mm] (c) at (75,-7) {Score $s$};
\draw[flow] (a)--(b); \draw[flow] (b)--(c);
\node[anchor=west,text=bluepanel,font=\footnotesize\bfseries] at (0,-16) {(b) Decision model (Kev)};
\node[tile,fill=bluepanel!8,minimum width=25mm,minimum height=18mm] (state) at (13,-28) {Shared state\\[1pt]Query + passage};
\foreach \y/\q/\id in {-23/Is it relevant?/1,-33/Is it needed?/2}{
\node[tile,draw=bluepanel!60,minimum width=31mm] (q) at (46,\y) {\q};
\node[tile,fill=bluepanel!10,minimum width=16mm] (p) at (75,\y) {$p_{\id}(\mathrm{yes})$};
\draw[flow] (state.east |- q.west)--(q.west);
\draw[flow] (q)--(p);
}
\end{tikzpicture}
\caption{A reranker returns one score. Kev can answer two separate questions about the same passage.}
\Description{A query and passage yield one instructed ranking score in panel a. In panel b, two isolated questions about a shared state yield separate yes probabilities for relevance and necessity.}
\label{fig:dm}
\end{figure}

Figure~\ref{fig:dm} shows how the two kinds of model score a passage. The cross-encoder in Figure~\ref{fig:dm}a scores the query and passage together. Our principal reranker, Qwen3-Reranker-8B, uses the probability of \emph{yes} under an editable instruction. Its training objective rewards ranking quality. In Figure~\ref{fig:dm}b, Kev answers separate questions about a shared state, here the same query and passage. Each question specifies its instructions and type, such as a rating or a yes/no decision. The model returns a probability for each option.

Jev defines the hosted interface \citep{typesafe2026api}. We also query Decider v1.2 through a hosted endpoint. Its released checkpoint \citep{perplexity2026decider} is fine-tuned from Qwen3.8-27B, the model behind Kev-27B. Kev \citep{palmer2026kev} encodes the state once and isolates questions by an attention mask or by separate rows sharing a cache. A pointer head compares each option delimiter with the final \textsc{decide} token. A temperature-scaled softmax converts the scores to probabilities.

Kev uses cross-entropy training on labeled decisions. The smaller models train an adapter and the pointer head. Kev-27B fully fine-tunes post-trained Qwen3.8-27B on more tasks and averages the weights with an adapter-trained checkpoint. Size thus also changes training data and procedure.

\subsection{Collections and measures}

We rerank the first 100 BM25 results in \texttt{rank\_llm\_data} \citep{pradeep2023rankzephyr}. Five collections come from the TREC Deep Learning track (DL19--23) \citep{craswell2020dl19,craswell2021reusable,craswell2025dl23} over MS MARCO \citep{bajaj2016msmarco}. The other five are BEIR collections \citep{thakur2021beir} with Anserini judgments \citep{yang2017anserini}. These are TREC-COVID \citep{voorhees2021treccovid}, NFCorpus \citep{boteva2016nfcorpus}, SciFact \citep{wadden2020scifact}, Touché and DBPedia \citep{hasibi2017dbpedia}. For Touché we also apply the revised human judgments (v3) \citep{thakur2024touche} to the original lists.

Our principal measure, nDCG@10, gives more credit for higher grades near the top of the list. We average over queries with a relevant document and break ranking ties in BM25 order. Within-query AUC averages the probability that a relevant passage outranks a nonrelevant passage for the same query, giving ties half credit.

The question ``Does the document answer the query?'' gives the ``answers'' wording. The ``relevant'' wording also credits information directly addressing the query. We abbreviate these as ans and rel and report paired results in that order. Following the original choice for Jev and Kev, our prespecified comparison uses ``answers'' for Jev and Kev-27B and ``relevant'' for Decider v1.2.

For the reproduction we use the official reranker prompts \citep{zhang2025qwen3emb,chen2024bgem3} and the original Kev-27B checkpoint. At 8B we compare Kev with two Qwen models: the prompted chat model in the ranking runs and Kev's own pretrained base in the matched training comparison (Table~\ref{tab:native}). We score untuned models by first-token $P(\text{yes})$. We rank by logits when available and otherwise by probabilities, except that Table~\ref{tab:repro} uses fp32 probabilities for Kev to match the original precision (\supp{H}). We truncate main-benchmark passages at 512 o200k tokens.

For multi-hop retrieval we developed a third wording, ``needed'', on the public MuSiQue-Ans development split \citep{trivedi2022musique}. It asks whether the passage states a required fact, including an intermediate fact such as the name of the author in the birthplace example. We wrote it after seeing development results and froze all wordings and the reranker instruction before testing. From that split we drew 600 development questions (596 scored) and held out 600 new compositions. Of these, 424 share a single-hop constituent with the development draw. On the other 176, ``needed'' still gained Decider 11.4 points [5.7, 17.1] (\supp{D}).

We obtain pointwise 95\% bootstrap intervals by resampling queries in pairs across systems, or questions on MuSiQue. We apply Holm correction to collection-level AUC contrasts across the eight collections with judged negatives. We correct separately across the eight collections for each comparison of completed judgments and across the fourteen Brier contrasts. We assess practical equivalence by two one-sided tests (TOST).

\availabilitynote Jev and Decider scores come from hosted endpoints. We did not check whether Decider's released weights reproduce them.

\section{Reproduction and full lists}
\label{sec:full}

\begin{table*}[!t]
\centering\footnotesize
\setlength{\tabcolsep}{1.6pt}
\begin{tabular*}{\textwidth}{@{\extracolsep{\fill}}l*{10}{r@{\extracolsep{0pt}\hspace{4pt}}r@{\extracolsep{\fill}}}@{}}
\toprule
 & \multicolumn{2}{c}{DL19} & \multicolumn{2}{c}{DL20} & \multicolumn{2}{c}{DL21} & \multicolumn{2}{c}{DL22} & \multicolumn{2}{c}{DL23} & \multicolumn{2}{c}{COVID} & \multicolumn{2}{c}{NFC} & \multicolumn{2}{c}{SciFact} & \multicolumn{2}{c}{Touché} & \multicolumn{2}{c}{DBPedia} \\
 & orig & $\Delta$ & orig & $\Delta$ & orig & $\Delta$ & orig & $\Delta$ & orig & $\Delta$ & orig & $\Delta$ & orig & $\Delta$ & orig & $\Delta$ & orig & $\Delta$ & orig & $\Delta$ \\
\midrule
BM25 & 50.6 & 0.0 & 48.0 & 0.0 & 44.6 & 0.0 & 26.9 & 0.0 & 26.2 & 0.0 & 59.5 & 0.0 & 32.2 & 0.0 & 67.9 & 0.0 & 44.2 & 0.0 & 31.8 & 0.0 \\
Jev ``answers'' & 71.1 & $-$0.0 & 68.1 & +0.7 & 68.5 & $-$0.6 & 47.2 & +0.1 & 45.2 & $-$0.2 & 82.4 & $-$0.9 & 37.2 & +0.1 & 79.1 & +0.2 & 31.3 & \textbf{$-$2.4} & 41.3 & +0.1 \\
Kev-8B ``answers'' & 69.0 & $-$0.2 & 63.1 & +0.3 & 61.9 & $-$0.2 & 38.6 & +0.1 & 36.4 & $-$0.1 & 80.6 & \textbf{$-$3.1} & 33.8 & $-$0.5 & 69.8 & $-$0.3 & 25.2 & \textbf{$-$1.2} & 39.0 & $-$0.6 \\
Kev-27B ``answers'' & 73.6 & $-$0.1 & 70.5 & $-$0.2 & 70.1 & +0.4 & 50.5 & $-$0.0 & 46.7 & $-$0.1 & 83.2 & $-$0.6 & 37.9 & +0.2 & 80.6 & $-$0.6 & 32.1 & \textbf{$-$2.4} & 45.2 & +0.2 \\
Kev-27B ``relevant'' & 73.4 & +0.6 & 71.0 & +0.1 & 70.1 & +0.0 & 51.3 & +0.1 & 46.8 & +0.1 & 85.5 & $-$0.2 & 38.3 & +0.4 & 79.9 & +0.1 & 34.0 & $-$0.7 & 47.5 & $-$0.4 \\
Qwen3-8B ``answers'' & 67.3 & $-$0.2 & 63.7 & $-$0.4 & 62.0 & +0.3 & 38.3 & +0.1 & 39.0 & $-$0.1 & 77.6 & $-$0.5 & 32.7 & $-$0.3 & 73.3 & $-$0.9 & 25.5 & \textbf{$-$1.2} & 31.6 & +0.3 \\
Qwen3-8B ``relevant'' & 70.4 & $-$0.3 & 64.9 & $-$0.2 & 65.8 & +0.2 & 41.4 & $-$0.2 & 42.1 & $-$0.0 & 80.2 & +0.0 & 34.1 & $-$0.4 & 72.8 & $-$0.5 & 24.0 & \textbf{$-$1.6} & 37.1 & $-$0.5 \\
Qwen3-Reranker-8B & 73.2 & $-$0.0 & 66.8 & $-$0.2 & 67.0 & $-$0.1 & 51.2 & $-$0.1 & 45.2 & $-$0.1 & 84.0 & +0.1 & 37.3 & +0.2 & 79.9 & $-$0.2 & 43.1 & \textbf{$-$2.9} & 46.2 & $-$0.4 \\
bge-reranker-v2-m3 & 72.4 & +0.0 & 68.1 & +0.0 & 66.1 & +0.0 & 51.5 & $-$0.1 & 45.1 & +0.0 & 74.8$^{\ddagger}$ & +3.6 & 33.8$^{\ddagger}$ & $-$0.2 & 73.5$^{\ddagger}$ & $-$0.4 & 39.9$^{\ddagger}$ & $-$2.5 & 41.9$^{\ddagger}$ & +2.5 \\
\bottomrule
\end{tabular*}

\caption{\textbf{Reruns mostly agree within one point.} $\Delta$ is our nDCG@10 minus the original; bold marks reruns more than one point away.}
\label{tab:repro}
\end{table*}

\begin{table*}[!t]
\centering\small
\begin{tabular*}{\textwidth}{@{\extracolsep{\fill}}lrrrrrrrrr@{}}
\toprule
 & & \multicolumn{2}{c}{Qwen3-8B chat} & \multicolumn{2}{c}{Kev-8B} & \multicolumn{2}{c}{Rerankers} & \multicolumn{2}{c}{Decider v1.2} \\
\cmidrule(lr){3-4}\cmidrule(lr){5-6}\cmidrule(lr){7-8}\cmidrule(lr){9-10}
Collection & BM25 & ans & rel & ans & rel & bge & Qwen3-Rr-8B & ans & rel \\
\midrule
DL19 & 50.6 & 67.1 & 70.1 & 68.7 & 71.3 & 72.4 & 73.2 & 71.4 & \textbf{73.7} \\
DL20 & 48.0 & 63.3 & 64.7 & 63.4 & 62.4 & 68.1 & 66.6 & 69.4 & \textbf{71.7} \\
DL21 & 44.6 & 62.3 & 66.0 & 61.7 & 61.2 & 66.1 & 66.9 & 68.8 & \textbf{71.5} \\
DL22 & 26.9 & 38.3 & 41.2 & 38.7 & 38.6 & 51.4 & 51.1 & 51.3 & \textbf{52.6} \\
DL23 & 26.2 & 38.9 & 42.0 & 36.3 & 37.7 & 45.1 & 45.1 & 46.2 & \textbf{47.3} \\
TREC-COVID & 59.5 & 77.1 & 80.3 & 77.5 & 80.6 & 78.3 & \textbf{84.2} & 77.8 & 83.9 \\
NFCorpus & 32.2 & 32.4 & 33.8 & 33.2 & 35.1 & 33.6 & 37.5 & 37.3 & \textbf{38.5} \\
SciFact & 67.9 & 72.5 & 72.3 & 69.5 & 74.4 & 73.1 & 79.6 & 79.3 & \textbf{80.4} \\
Touché & 44.2 & 24.3 & 22.4 & 24.0 & 26.6 & 37.4 & \textbf{40.2} & 22.7 & 30.8 \\
DBPedia & 31.8 & 31.9 & 36.6 & 38.4 & 38.9 & 44.4 & 45.8 & 41.0 & \textbf{47.1} \\
\midrule
Average (10) & 43.2 & 50.8 & 52.9 & 51.1 & 52.7 & 57.0 & 59.0 & 56.5 & 59.8 \\
Without Touché (9) & 43.1 & 53.8 & 56.3 & 54.2 & 55.6 & 59.2 & 61.1 & 60.3 & 63.0 \\
\midrule
Touché v3 qrels & 73.0 & 44.0 & 42.8 & 38.4 & 43.5 & \textbf{61.6} & 60.5 & 40.9 & 50.3 \\
\bottomrule
\end{tabular*}

\caption{\textbf{Full lists.} Decider ``relevant'' minus Qwen3-Reranker-8B is +0.75 [$-$0.11, +1.63] nDCG@10 points. Excluding Touché, the margin is +1.87 points. Bold marks the best reranked score per row.}
\label{tab:full}
\end{table*}

We reproduce the main 8B result (Table~\ref{tab:full}). With unjudged passages counted as nonrelevant, the reranker beats both Kev and the prompted Qwen chat model in every row of the ten-collection comparison. The averages use the original Touché judgments. Under either wording Kev and chat have much the same average. Against its actual training base, though, Kev-8B gains .037 within-query AUC (Section~\ref{sec:calib}).

Table~\ref{tab:repro} compares our scores with those of \citet{dinzinger2026s1}. The BM25 scores agree to one decimal on all ten collections, although this cannot establish that the candidate lists are identical. Reruns agree within one point on eight collections under each wording and seven under both (\supp{H}). The bge entries marked $^{\ddagger}$ are literature values outside this comparison. Truncation explains much of the reranker's Touché shortfall (\supp{F}). The 3.1-point shortfall for Kev-8B ``answers'' on TREC-COVID remains unexplained.

All prespecified DL19--20 reruns met the 1.5-point tolerance, the largest difference being 0.69 points. We amended a separate Kev-27B probability check before scoring (\supp{H}). At 27B our Kev scores agree within 0.6 points except on Touché, where both wordings score lower. To check the reported 27B result we had to use the released runs. The original fine-tuned reranker, Ours-27B, scores 59.6 against 60.1 for jointly scored Kev ``answers''. Only one of ten differences passes Holm correction. We recovered the point estimates and significance decisions but could not independently reproduce them without the reranker weights. We did not rerun the original comparisons at other backbone sizes or the fixed-threshold retrieval experiment.

For passages scored in isolation, every unrounded mean DL expected calibration error (ECE) agrees within .001 (\supp{A}). At 8B Kev has lower error than the reranker under ``answers'' and higher error under ``relevant''.

\begingroup

\section{Unjudged passages}
\label{sec:holes}

\subsection{Unequal exposure}

We held the rankings fixed and varied the credit given to unjudged top-ten passages, or \emph{holes}. For the audit and the comparisons on judged pairs we use collections with explicit negative judgments. NFCorpus, SciFact and the Anserini Touché judgments lack negatives. We therefore use Touché v3 on the original lists and omit NFCorpus and SciFact.

Across the eight collections with judged negatives, Kev-8B has about 1.7 times as many holes as the reranker.

We began with the union of the top tens from BM25, both Decider wordings and the two rerankers on DL19--23, TREC-COVID, DBPedia and Touché, using v3 throughout this comparison. The union contained 5,513 holes among 19,232 pairs. We separately added the top ten of each Kev-8B or prompted Qwen3-8B run to this pool, grading 5,224 additional pairs across runs. Official and completed scores use the same lists.

\subsection{A placebo for missing judgments}

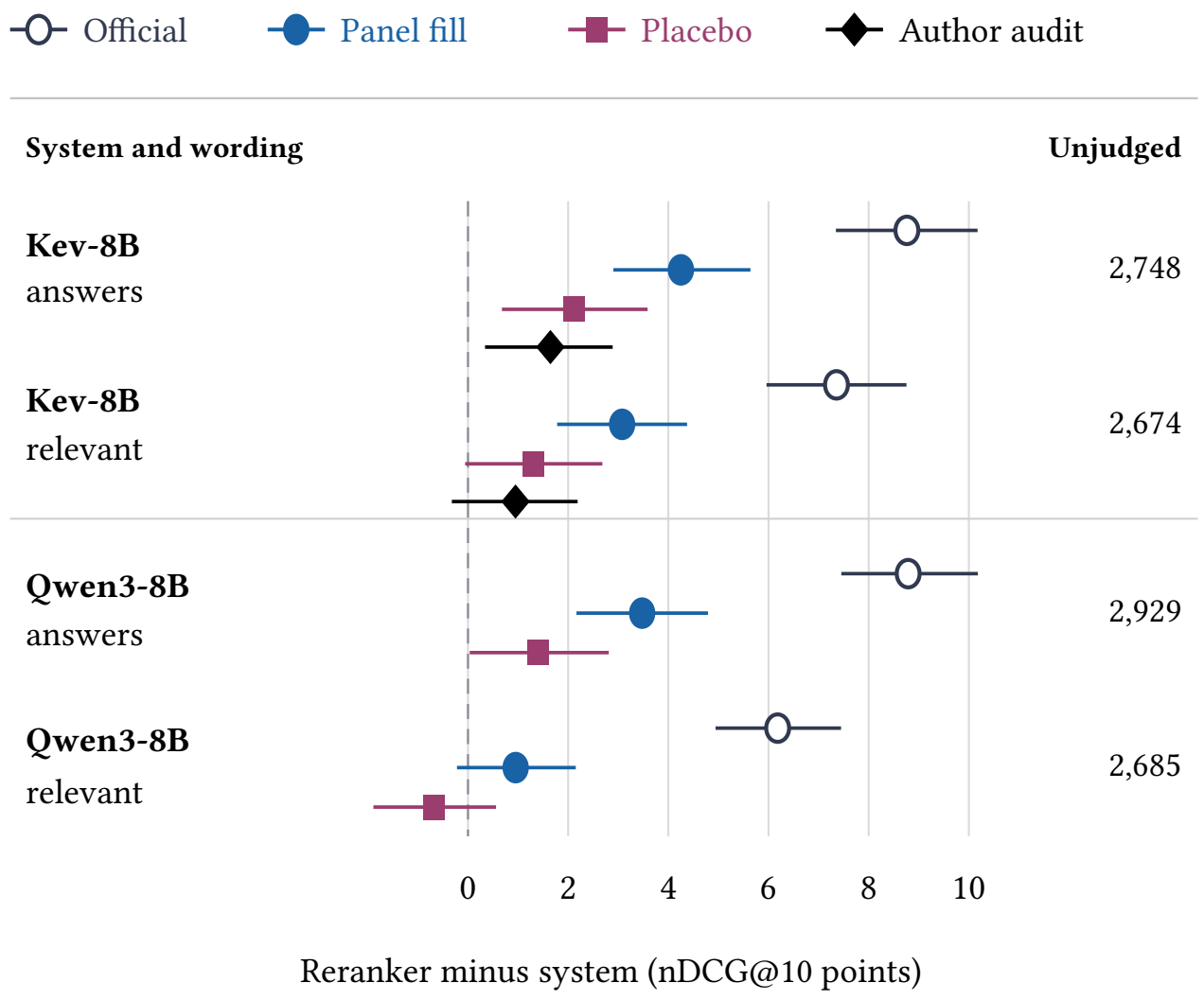
\begin{figure}[t]
\centering
\begin{tikzpicture}[x=1mm,y=1.2mm,font=\footnotesize]
\draw[ink,line width=.75pt] (0,5)--(4,5);
\node[anchor=west,text=ink,font=\footnotesize] at (4,5) {Official};
\draw[ink,fill=white,thick] (2,5) circle (.8);
\draw[bluepanel,line width=.75pt] (18,5)--(22,5);
\node[anchor=west,text=bluepanel,font=\footnotesize] at (22,5) {Panel fill};
\fill[bluepanel] (20,5) circle (.92);
\draw[plum,line width=.75pt] (39,5)--(43,5);
\node[anchor=west,text=plum,font=\footnotesize] at (43,5) {Placebo};
\fill[plum] (41,5) ++(-.73,-.73) rectangle ++(1.46,1.46);
\draw[black,line width=.75pt] (57,5)--(61,5);
\node[anchor=west,text=black,font=\footnotesize] at (61,5) {Author audit};
\fill[black] (59,5) ++(0,1) -- ++(1,-1) -- ++(-1,-1) -- ++(-1,1) -- cycle;
\draw[black!25] (0,1)--(83,1);
\node[anchor=west,font=\scriptsize\bfseries] at (0,-2) {System and wording};
\node[anchor=east,font=\scriptsize\bfseries] at (83,-2) {Unjudged};
\draw[black!14] (32,-5)--(32,-42);
\node at (32,-45) {$0$};
\draw[black!14] (39,-5)--(39,-42);
\node at (39,-45) {$2$};
\draw[black!14] (46,-5)--(46,-42);
\node at (46,-45) {$4$};
\draw[black!14] (53,-5)--(53,-42);
\node at (53,-45) {$6$};
\draw[black!14] (60,-5)--(60,-42);
\node at (60,-45) {$8$};
\draw[black!14] (67,-5)--(67,-42);
\node at (67,-45) {$10$};
\draw[ink!60,densely dashed] (32,-5)--(32,-42);
\draw[black!18] (0,-23.5)--(83,-23.5);
\node[anchor=west] at (0,-7.6) {\textbf{Kev-8B}};
\node[anchor=west] at (0,-10.4) {answers};
\node[anchor=east,font=\footnotesize] at (83,-9) {2,748};
\draw[ink,line width=.7pt] (67.61,-6.7)--(57.71,-6.7);
\draw[ink,fill=white,thick] (62.67,-6.7) circle (.8);
\draw[bluepanel,line width=.7pt] (51.74,-9)--(42.16,-9);
\fill[bluepanel] (46.88,-9) circle (.92);
\draw[plum,line width=.7pt] (44.55,-11.3)--(34.37,-11.3);
\fill[plum] (39.41,-11.3) ++(-.73,-.73) rectangle ++(1.46,1.46);
\draw[black,line width=.7pt] (42.11,-13.5)--(33.19,-13.5);
\fill[black] (37.76,-13.5) ++(0,1) -- ++(1,-1) -- ++(-1,-1) -- ++(-1,1) -- cycle;
\node[anchor=west] at (0,-16.6) {\textbf{Kev-8B}};
\node[anchor=west] at (0,-19.4) {relevant};
\node[anchor=east,font=\footnotesize] at (83,-18) {2,674};
\draw[ink,line width=.7pt] (62.64,-15.7)--(52.86,-15.7);
\draw[ink,fill=white,thick] (57.75,-15.7) circle (.8);
\draw[bluepanel,line width=.7pt] (47.31,-18)--(38.23,-18);
\fill[bluepanel] (42.77,-18) circle (.92);
\draw[plum,line width=.7pt] (41.39,-20.3)--(31.8,-20.3);
\fill[plum] (36.55,-20.3) ++(-.73,-.73) rectangle ++(1.46,1.46);
\draw[black,line width=.7pt] (39.66,-22.5)--(30.87,-22.5);
\fill[black] (35.32,-22.5) ++(0,1) -- ++(1,-1) -- ++(-1,-1) -- ++(-1,1) -- cycle;
\node[anchor=west] at (0,-27.6) {\textbf{Qwen3-8B}};
\node[anchor=west] at (0,-30.4) {answers};
\node[anchor=east,font=\footnotesize] at (83,-29) {2,929};
\draw[ink,line width=.7pt] (67.63,-26.7)--(58.09,-26.7);
\draw[ink,fill=white,thick] (62.76,-26.7) circle (.8);
\draw[bluepanel,line width=.7pt] (48.77,-29)--(39.58,-29);
\fill[bluepanel] (44.17,-29) circle (.92);
\draw[plum,line width=.7pt] (41.84,-31.3)--(32.12,-31.3);
\fill[plum] (36.91,-31.3) ++(-.73,-.73) rectangle ++(1.46,1.46);
\node[anchor=west] at (0,-36.6) {\textbf{Qwen3-8B}};
\node[anchor=west] at (0,-39.4) {relevant};
\node[anchor=east,font=\footnotesize] at (83,-38) {2,685};
\draw[ink,line width=.7pt] (58.07,-35.7)--(49.3,-35.7);
\draw[ink,fill=white,thick] (53.64,-35.7) circle (.8);
\draw[bluepanel,line width=.7pt] (39.53,-38)--(31.23,-38);
\fill[bluepanel] (35.33,-38) circle (.92);
\draw[plum,line width=.7pt] (33.96,-40.3)--(25.39,-40.3);
\fill[plum] (29.62,-40.3) ++(-.73,-.73) rectangle ++(1.46,1.46);
\node[font=\footnotesize] at (42,-50) {Reranker minus system (nDCG@10 points)};
\end{tikzpicture}
\caption{Average gaps across eight collections with 95\% intervals. Positive values favor the reranker, as in Table~\ref{tab:human-audit}. Zero marks parity. Diamonds give the common-gain author-audit estimate for Kev-8B. Counts show unjudged top-ten passages. The reranker has 1,598. Qwen3-8B is the prompted chat model.}
\Description{Panel fill narrows the ranking deficit for Kev and prompted Qwen. The membership placebo shifts both further toward parity.}
\label{fig:pool}
\end{figure}

How much does the gap shrink if we give credit without reading the passages? Within each collection we grouped passages by whether they appeared in the reranker's top ten, the competing system's, both or neither. Our placebo assigns each hole the mean official grade of judged passages in its group. It uses each system's retrieval behavior but never reads the query or passage text. As a simpler baseline we gave every hole grade 1.

Our two-judge panel consisted of GPT-6.1-terra and Claude Haiku 5.5 using the UMBRELA prompt. We averaged the judges' grades, capping each at 2 outside DL.

We calibrated the panel within each collection by subdividing these groups by panel grade. For each hole we used the mean official grade of judged passages in its subgroup. If fewer than ten were judged, we pooled across membership at that panel grade. All systems in a comparison share the completed judgments. We resampled queries within collections 10,000 times and refitted both methods on each draw.

The placebo closed more of Kev's deficit than the calibrated panel under both wordings ($p<.001$ for each, Figure~\ref{fig:pool}). Even giving every hole grade 1 closed more than the panel did, 67\% versus 51\% and 71\% versus 58\%.

\subsection{Predicting individual grades}

\begin{table}[H]
\centering\small
\setlength{\tabcolsep}{2pt}
\begin{tabular*}{\columnwidth}{@{\extracolsep{\fill}}lrrrrc@{}}
\toprule
Audit & Holes & Raw & Panel & Placebo & Panel $-$ placebo \\
\midrule
Answers & 91 & .197 & .493 & .690 & $-.197~[-.374,-.023]$ \\
Relevant & 88 & .192 & .443 & .671 & $-.228~[-.410,-.055]$ \\
\midrule
\multicolumn{5}{@{}l}{Kev only, answers} & $-.04~[-.27,.19]$ \\
\multicolumn{5}{@{}l}{Kev only, relevant} & $-.10~[-.37,.15]$ \\
\bottomrule
\end{tabular*}
\caption{\textbf{Predicting the author's grades.} Design-weighted mean squared error for uncalibrated judges (Raw), calibrated panel and placebo. The last column gives paired differences with 95\% intervals, including separate estimates for Kev-only holes.}
\label{tab:grades}
\end{table}

One author graded \HumanAuditHoles{} previously unjudged passages from 168 query clusters using the four-level UMBRELA rubric. System identity, collection and judgment status were hidden. We stratified the sample by collection, system membership and rank band and weighted passages by inverse inclusion probability. The author also graded \HumanAuditControls{} DL controls, five per NIST grade. On DL controls the author matched NIST on \HumanAuditControlsANistExactCount{}/\HumanAuditControls{} grades (linear-weighted $\kappa=\auditci{ControlsANistKappa}$).

On audited holes retrieved by Kev-8B or the reranker, the calibrated panel had lower design-weighted mean squared error against the author's capped grades than the placebo under both wordings (Table~\ref{tab:grades}). The advantage came mainly from reranker-only holes and is uncertain on Kev-only holes. The uncalibrated judges predicted the author's grades most accurately.

\subsection{Recovering known differences}

\begin{table*}[!t]
\centering\footnotesize
\renewcommand{\arraystretch}{0.95}
\setlength{\tabcolsep}{2pt}
\begin{tabular*}{\textwidth}{@{\extracolsep{\fill}}lrrrrrrr@{}}
\toprule
& & & & & \multicolumn{3}{c}{Audit-based} \\
\cmidrule(l){6-8}
Wording & Official & Condensed & Panel fill & Placebo & Common gain & Stratified & Closed (\%) \\
\midrule
Answers & \auditci{AnswersAllOfficialDeficit} & 3.00 [1.87, 4.17] & \auditci{AnswersAllPanelDeficit} & \auditci{AnswersAllPlaceboDeficit} & \auditci{AnswersAllCommonHumanDeficit} & \auditci{AnswersAllDirectHumanDeficit} & 81 [70, 96] \\
Relevant & \auditci{RelevantAllOfficialDeficit} & 2.51 [1.37, 3.65] & \auditci{RelevantAllPanelDeficit} & \auditci{RelevantAllPlaceboDeficit} & \auditci{RelevantAllCommonHumanDeficit} & \auditci{RelevantAllDirectHumanDeficit} & 87 [73, 105] \\

\midrule
\multicolumn{8}{@{}l}{Excluding Touché} \\
\addlinespace[2pt]
Answers & \auditci{AnswersWithoutToucheOfficialDeficit} & 3.15 [1.92, 4.39] & \auditci{AnswersWithoutTouchePanelDeficit} & \auditci{AnswersWithoutTouchePlaceboDeficit} & \auditci{AnswersWithoutToucheCommonHumanDeficit} & \auditci{AnswersWithoutToucheDirectHumanDeficit} & 66 [54, 84] \\
Relevant & \auditci{RelevantWithoutToucheOfficialDeficit} & 2.74 [1.49, 3.97] & \auditci{RelevantWithoutTouchePanelDeficit} & \auditci{RelevantWithoutTouchePlaceboDeficit} & \auditci{RelevantWithoutToucheCommonHumanDeficit} & \auditci{RelevantWithoutToucheDirectHumanDeficit} & 74 [59, 96] \\
\bottomrule
\end{tabular*}
\caption{\textbf{Reranker minus Kev-8B in nDCG@10 points.} Collections have equal weight (eight with Touché v3 above, seven below). The last column gives the share closed by common gain, our primary estimate. Stratified uses weighted audit means by collection, membership and rank band. Intervals are pointwise 95\% from 10,000 paired query-cluster refits conditional on one assessor and the fitted groups. Condensed drops holes before scoring.}
\label{tab:human-audit}
\end{table*}

Assessors later judged some of the passages that were holes in the original Touché collection \citep{thakur2024touche}. We fitted each method to the zero-inclusive original BEIR judgments. We then added only the newly judged top-ten passages, 208 under ``answers'' and 220 under ``relevant'', and compared each method's predictions with the new grades and with the resulting change in the gap.

The panel's mean squared error on the later grades was .09 lower than the placebo's under both wordings ([.01, .17] and [.02, .18]). The uncalibrated grades did worse than either (.59 against .44 and .53), the reverse of their rank against the author. For the change in the gap, the placebo came closer under ``answers'' and the panel under ``relevant''. Neither advantage was reliable: placebo minus panel absolute error was $-$0.88 [$-$1.83, 1.51] and +0.22 [$-$1.76, 2.13] points. Better grades and better recovery of a comparison are separate properties.

Later judgments moved the gap in both directions. On Touché, assessors reached 54\% of the reranker-only holes under ``answers'' but 18\% of the Kev-only holes, and the lead grew by 6.11 [2.00, 10.21] points, from 16.2 to 22.3. On DL21, a second NIST round \citep{voorhees2022toomany} narrowed the lead under both wordings, by 1.41 [0.34, 2.68] and 1.64 [0.47, 3.00] points (\supp{B}).

These passages cover only part of each system's holes. To control which judgments are missing, we hid official judgments for passages in only one system's top ten and filled only those, leaving real holes unjudged. The original gap was therefore known. Our primary masks follow each system's observed number of holes per query as far as the judged passages allow. Within queries they favor passages whose ranks and retrieval patterns resemble real holes. We refitted both methods without the hidden grades. Recovery above 100\% means a method moved the gap too far. \supp{B} gives the sampling procedure and its coverage.

\begin{table}[H]
\centering\small
\setlength{\tabcolsep}{1pt}
\begin{tabular*}{\columnwidth}{@{\extracolsep{\fill}}lrrrrr@{}}
\toprule
& Correction & \multicolumn{2}{c}{Recovered (\%)} & \multicolumn{2}{c}{Abs.\ err., mean gap} \\
\cmidrule(lr){3-4}\cmidrule(l){5-6}
Mask allocation & required & Panel & Placebo & Panel & Placebo \\
\midrule
Hole-like (primary) & 2.0/2.0 & 102/104 & 138/141 & .09/.11 & .76/.82 \\
Uniform within query & 2.1/2.1 & 105/103 & 134/132 & .12/.11 & .71/.68 \\
Capped per side & 0.5/0.7 & 18/61 & 124/149 & .43/.27 & .14/.33 \\
Passage-uniform & 2.3/2.5 & 106/105 & 105/103 & .17/.15 & .17/.15 \\
\bottomrule
\end{tabular*}\par
\smallskip
\begin{tabular*}{\columnwidth}{@{\extracolsep{\fill}}lrrr@{}}
\toprule
Signed error, mean gap & Raw & Panel & Placebo \\
\midrule
Answers & $+$1.39 & $+$0.04 & $+$0.76 \\
Relevant & $+$1.38 & $+$0.08 & $+$0.82 \\
\bottomrule
\end{tabular*}
\caption{\textbf{Recovering a known gap.} We draw 100 masks per collection on passages exclusive to Kev-8B or the reranker (answers/relevant). Corrections and errors are in nDCG@10 points. Absolute error is taken on the eight-collection mean gap of each mask, then averaged over masks. Signed errors use the primary masks and are positive for overshoots toward Kev. Their 95\% query-bootstrap intervals with fills held fixed are [$-$0.21, 0.29] and [$-$0.20, 0.39] for the panel and [0.44, 1.09] and [0.48, 1.19] for the placebo. Raw uses uncalibrated grades.}
\label{tab:masks}
\end{table}

On these primary masks the panel restored 102\% and 104\% of the required correction to the eight-collection mean and the placebo 138\% and 141\% (Table~\ref{tab:masks}). Across masks, the placebo's absolute error in the mean gap exceeded the panel's by 0.67 [0.23, 0.89] points under ``answers'' and 0.70 [0.28, 0.91] under ``relevant''. The panel was also more accurate in all ten additional system comparisons, with intervals excluding zero in five (\supp{B}).

Closer grades did not guarantee closer recovery. On the same hidden passages, the uncalibrated judges had slightly lower squared error than the placebo (.960 versus .981 and .959 versus 1.009), yet they overshot the correction by more (1.39 versus 0.76 points and 1.38 versus 0.82). The reference grades matter too. Calibration more than doubled the judges' error against the author but cut it by a third against the hidden official grades, and nearly removed the overshoot.

The result depends on which judgments we hide. Masks spread uniformly over passages leave no detectable difference in absolute error for the mean gap, and separate caps on each side leave the comparison inconclusive (\supp{B}).

\subsection{What remains of the reranker's lead?}

To estimate the remaining gap we capped the author's grades at 2 outside DL and gave each hole the weighted mean audit gain for its collection and panel grade, or the collection mean where that group was empty. A shared passage thus receives the same gain in both lists and in the ideal ranking. We adopted this common gain after grading, because the planned ratio for each system assigned some gains above the grade maximum.

The reranker stayed ahead by an estimated 1.65 and 0.95 points; the interval for ``relevant'' includes zero (Table~\ref{tab:human-audit}). Under the primary conversion, the placebo's gaps of 2.12 and 1.30 points lie closer to these estimates than the calibrated panel's 4.25 and 3.08, even though the panel predicts the author's individual grades more accurately. Proximity alone cannot establish accuracy, because the audit gap is itself an estimate.

The conversion from four grades to three matters. Across seven conversions the gap shrank by 64--81\% under ``answers'' and 69--87\% under ``relevant'', or by 46--66\% and 52--74\% without Touché. The reranker kept its estimated average lead under every conversion (\supp{B}). Later Touché grades averaged 1.43--1.53 on exclusive holes, below the 1.89--1.90 that the audit would assign them.

\subsection{Public runs}

How often could credit for holes change the winner? We applied the audit mean for each collection to top-ten holes in 847 public runs on 11 collections, using the pooled mean for NFCorpus, SciFact and DL-Hard. We compared distinct rankings within collections and gave each pair equal weight after omitting official ties. Holding the official ideal DCG (IDCG) fixed isolates credit at retrieved ranks.

\begin{table}[H]
\centering\footnotesize
\begin{tabular*}{\columnwidth}{@{\extracolsep{\fill}}lrrr@{}}
\toprule
Run pairs & Pairs & Fixed & Refit \\
\midrule
Excluding Touché & 43,232 & 6.7\% & 6.3\% \\
Official gap $<2$ points & 9,105 & 20.2\% & 19.6\% \\
Official gap 2--5 points & 9,331 & 6.8\% & 6.2\% \\
Official gap $>5$ points & 24,796 & 1.8\% & 1.5\% \\
Pool-era vs pool-era & 4,924 & 1.1\% & 1.1\% \\
Newer vs pool-era & 12,674 & 8.0\% & 7.8\% \\
\midrule
Including Touché & 48,692 & 11.3\% & 10.4\% \\
\bottomrule
\end{tabular*}
\caption{\textbf{Hypothetical reversals among public run pairs.} Fixed retains official IDCG. Refit includes imputed gains in a shared ideal per query. All rows except the last exclude Touché. SciFact ties all pairs (\supp{B}).}
\label{tab:census}
\end{table}

Outside Touché, the assumed credit would reverse 20.2\% of comparisons less than two points apart and 1.8\% of those more than five points apart (Table~\ref{tab:census}). DBPedia accounts for more than half of the reversals.

\section{Ranking and calibration}
\label{sec:calib}

\subsection{Ranking on judged pairs}

\begin{table*}[!t]
\centering\small
\begin{tabular*}{\textwidth}{@{\extracolsep{\fill}}lrrrrrrrr@{}}
\toprule
 & \multicolumn{5}{c}{Within-query AUC (judged pairs)} & \multicolumn{3}{c}{Condensed nDCG@10} \\
\cmidrule(lr){2-6}\cmidrule(lr){7-9}
 & & & \multicolumn{2}{c}{Decider} & & & \multicolumn{2}{c}{Decider} \\
\cmidrule(lr){4-5}\cmidrule(lr){8-9}
Collection & bge & Qwen3-Rr-8B & ans & rel & rel$-$Qwen3-Rr-8B [95\% CI] & Qwen3-Rr-8B & ans & rel \\
\midrule
DL19 & 0.885 & 0.891 & 0.903 & 0.918 & +0.027 [+0.011, +0.046]$^{*}$ & 73.8 & 74.1 & 75.1 \\
DL20 & 0.874 & 0.889 & 0.894 & 0.900 & +0.011 [$-$0.010, +0.030] & 66.9 & 70.7 & 72.5 \\
DL21 & 0.849 & 0.878 & 0.903 & 0.907 & +0.029 [+0.010, +0.046]$^{*}$ & 67.9 & 71.9 & 73.0 \\
DL22 & 0.851 & 0.856 & 0.872 & 0.858 & +0.002 [$-$0.028, +0.030] & 51.5 & 53.6 & 54.2 \\
DL23 & 0.798 & 0.816 & 0.842 & 0.840 & +0.024 [$-$0.005, +0.054] & 47.1 & 49.6 & 50.5 \\
TREC-COVID & 0.769 & 0.827 & 0.809 & 0.851 & +0.024 [+0.002, +0.046] & 84.5 & 81.8 & 86.6 \\
DBPedia & 0.787 & 0.809 & 0.799 & 0.840 & +0.031 [+0.019, +0.042]$^{*}$ & 52.1 & 51.2 & 54.6 \\
Touché v3 qrels & 0.581 & 0.613 & 0.724 & 0.794 & +0.181 [+0.096, +0.269]$^{*}$ & 81.2 & 84.2 & 88.7 \\
\bottomrule
\end{tabular*}

\caption{\textbf{Decider leads the reranker on judged pairs.} Stars mark Holm-adjusted significance.}
\label{tab:judged}
\end{table*}

Condensed nDCG@10 drops holes before scoring \citep{sakai2007bpref}. Within-query AUC requires both positive and negative judgments. The minimum positive grade is 2 on DL and 1 on BEIR.

Table~\ref{tab:judged} shows that Decider ``relevant'' beats the reranker in AUC on all eight collections. The largest difference is on Touché, where it passes Holm correction as it does on DL19, DL21 and DBPedia. Our preregistered test of whether decision training improves ranking at 27B required Holm-significant wins over the untuned backbone on five of eight collections; two wins fall short (\supp{H}).

\subsection{What do emitted grades discard?}

We compare the most probable token on the UMBRELA scale (the \emph{emitted grade}) with the probability-weighted mean of grades 0--3 (the \emph{expected grade}, $E[g]$). Both Qwen models use the untuned backbone's vocabulary projection. IBM Granite 4.2 30B uses its own.

\begin{table}[H]
\centering\footnotesize
\setlength{\tabcolsep}{2pt}
\begin{tabular*}{\columnwidth}{@{\extracolsep{\fill}}lccc@{}}
\toprule
Within-query AUC & \shortstack{Untuned\\Qwen3.8-27B} & Kev-27B & Granite \\
\midrule
Emitted grade & .825 & .833 & .793 \\
Expected grade & .873 & .880 & .855 \\
$P(g\geq 2)$ & .872 & .881 & .860 \\
Mean of 8 samples & .862 & .870 & .841 \\
\midrule
Expected $-$ emitted & +.049$^{*}$ & +.047$^{*}$ & +.062$^{*}$ \\
 & [.041, .056] & [.040, .054] & [.053, .071] \\
Expected $-$ Decider & $-$.005$^{\approx}$ & +.001$^{\approx}$ & $-$.023 \\
 & [$-$.012, .001] & [$-$.005, .007] & [$-$.033, $-$.014] \\
\midrule
Kev $-$ untuned ($E[g]$) & \multicolumn{3}{c}{+.006$^{\approx}$ [.002, .011]} \\
\midrule
Cand.-ideal nDCG@10$^{\dagger}$ & 73.4$\to$78.3 & 74.6$\to$79.6 & 69.8$\to$75.3 \\
\bottomrule
\end{tabular*}

\caption{\textbf{Expected grades improve ranking.} Includes the 1,000 pilot pairs (\supp{A}). We use Decider's archived ``relevant'' $P(\text{yes})$. Brackets give 95\% CIs. $^*$ marks Holm $p<.001$ and $^{\approx}$ marks TOST equivalence within $\pm$.015 using a 90\% interval. $^{\dagger}$Emitted $\to$ expected, with the ideal taken over judged candidates.}
\label{tab:e1}
\end{table}

We compared the two scores on 14,708 NIST-judged pairs from 308 DL queries (Table~\ref{tab:e1}). The 288 queries with both classes enter within-query AUC. Expected grades improved AUC for every model, with all three gains passing Holm correction.

The source of the gain becomes clear if we use the expected grade only to break ties between emitted grades. This recovers nearly the entire gain, leaving less than .001 AUC in every model. Nearly all the gain comes from ordering passages that share an emitted grade (\supp{A}).

\begin{table}[H]
\centering\footnotesize
\begin{tabular*}{\columnwidth}{@{\extracolsep{\fill}}lcc@{}}
\toprule
Score & 8B & 27B \\
\midrule
Kev native isolated (ans / rel) & .810 / .820 & .873 / .875 \\
Kev native joint (ans / rel) & .764 / .777 & .883 / .881 \\
Kev LM-head $E[g]$ & .823 & .880 \\
Untuned LM-head $E[g]$ & .786 & .873 \\
\midrule
$E[g]$ minus isolated ans & +.013 & +.006 \\
Joint minus isolated ans & $-$.046 & +.010 \\
\bottomrule
\end{tabular*}
\caption{\textbf{Matched readouts on 14,708 judged DL pairs.} Mean within-query AUC. Joint scores condition on the full candidates.}
\label{tab:native}
\end{table}

Table~\ref{tab:native} shows that expected grades beat Kev's isolated ``answers'' pointer scores at both sizes.

For a matched comparison we fix the vocabulary projection within size. Against its training base, Qwen3-8B-Base, Kev gains .037 [.026, .048] AUC with expected grades. At 27B it gains .006, against .047 from replacing Kev's emitted grade with its expected grade.

Kev-27B and its backbone meet the $\pm$.015 equivalence margin on all six scoring rules when we integrate over sampled grades. Joint equivalence fails on the archived draws and without pilot pairs (\supp{A}).

\subsection{Calibration and resolution}

\begin{table*}[!t]
\centering\small
\begin{tabular*}{\textwidth}{@{\extracolsep{\fill}}lrrrrrrrrrr@{}}
\toprule
 & \multicolumn{4}{c}{Native ECE (unfitted)} & \multicolumn{4}{c}{Brier, Platt on 100 labels} & \multicolumn{2}{c}{Resolution, Platt} \\
\cmidrule(lr){2-5}\cmidrule(lr){6-9}\cmidrule(lr){10-11}
Collection & D-ans & D-rel & Qwen3-Rr & bge & D-ans & D-rel & Qwen3-Rr & bge & Brier-selected & Qwen3-Rr \\
\midrule
DL19 & \textbf{.063} & .148 & .124 & .156 & .124 & \textbf{.122} & .152 & .170 & .119 & .089 \\
DL20 & \textbf{.124} & .202 & .189 & .212 & \textbf{.106} & \textbf{.106} & .117 & .120 & .070 & .058 \\
DL21 & \textbf{.134} & .248 & .310 & .291 & .147 & \textbf{.140}$^{*}$ & .162 & .169 & .085 & .065 \\
DL22 & \textbf{.056} & .160 & .298 & .226 & \textbf{.094}$^{*}$ & .101 & .106 & .110 & .044 & .032 \\
DL23 & \textbf{.139} & .223 & .365 & .269 & \textbf{.127} & .131 & .134 & .138 & .035 & .027 \\
TREC-COVID & .230 & \textbf{.115} & .130 & .125 & .154 & \textbf{.136}$^{*}$ & .157 & .174 & .098 & .082 \\
DBPedia & .172 & \textbf{.077} & .143 & .132 & .160 & \textbf{.125}$^{*}$ & .165 & .164 & .110 & .072 \\
\bottomrule
\end{tabular*}
\caption{\textbf{Calibration by wording.} D is Decider. Resolution uses Decider's lower-Brier wording per collection, chosen in hindsight. Section~\ref{sec:calib} also evaluates selection on separate queries. Stars mark Holm-adjusted Brier significance.}
\label{tab:brier}
\end{table*}

A well-calibrated probability corresponds to an observed relevance rate. We measure expected calibration error by averaging the absolute differences between predicted and observed rates in 15 equal-width bins, weighted by bin size. In Table~\ref{tab:brier}, Decider has the lowest native ECE of the three systems on every collection if we match the question to the relevance threshold. We use ``answers'' on DL, which requires grade 2 or 3, and ``relevant'' on TREC-COVID and DBPedia, which also count grade 1. This compares two wordings with one reranker instruction.

After Platt scaling \citep{platt1999probabilistic}, Decider's Brier advantage over the reranker comes chiefly from Murphy resolution: its scores better separate passages into groups with different observed relevance rates. Four improvements pass Holm correction with the lower-Brier wording selected in hindsight. When we select the wording on separate queries, Decider retains lower Brier scores and higher resolution on held-out queries in all seven collections (\supp{A}).

\section{Evidence needs in multi-hop retrieval}
\label{sec:construct}

Can we retrieve every link in a chain by explicitly asking for necessary evidence? Both benchmarks include every supporting passage among the candidates. We measure the fraction of questions for which all supporting passages rank in the first five (complete-chain recall@5).

On held-out MuSiQue questions, changing ``relevant'' to ``needed'' raises Decider's recall from 58.7\% to 73.2\%. This puts it 8.5 points ahead of the instructed reranker (\supp{D}). We selected the wording on development data and kept the reranker instruction fixed, so the comparison also reflects prompt selection. On the development questions, Kev-27B already reached 69.1\% with ``relevant'' and did not detectably gain from ``needed'' (69.5\%), against 58.9\% and 72.7\% for Decider.

On 600 MultiHop-RAG questions \citep{tang2024multihoprag}, the same change improves recall by 4.5 points for Decider and 2.8 for Kev-27B (\supp{D}).

\par
\endgroup

\section{Limitations}
\label{sec:limits}

The sole assessor knew the hypothesis. The intervals cannot capture variation across assessors. Masking can test only holes similar to judged passages, and 28.0\% of real Kev-only holes under ``answers'' fall on queries with no such passage to hide. The audit estimate assumes that grades transfer to unaudited holes in the same group. The comparisons of grade predictions, the later-judgment test and the masking experiments are exploratory. Touché v3 has a median of four judged negatives per query.

We ran Decider only through its hosted endpoint. Its training data are only partly described and could overlap with the benchmarks (\supp{H}). The Ours-27B weights remain unreleased. Both multi-hop experiments measure ordering within sets that already contain all the evidence.

\section{Conclusion}\label{sec:conclusion}

The reranker beat Kev-8B on all ten collections. A placebo that never read a passage closed more of the average gap than a calibrated panel, yet it predicted human grades less accurately and overshot a known correction by more. How far a correction shrinks the gap says little about whether it is right. Neither do better grades alone: on the same hidden passages, the uncalibrated judges graded slightly better than the placebo but overshot the correction by more.

What we ask a decision model matters too. Asking Decider for ``needed'' instead of ``relevant'' evidence raised complete-chain recall on held-out MuSiQue by 14.5 points.

For a new comparison, report how many unjudged passages each system returns in its top ten. Hold the rankings fixed and include a text-free baseline when filling the gaps. Test predicted grades against human grades on previously unjudged passages. Separately, test whether the method predicts the change that later judgments produce, or restores a known difference after judgments are hidden.

\section*{GenAI Usage Disclosure}
AI assistants (Anthropic's Claude via Claude Code and OpenAI's GPT via Codex) helped write and refactor the analysis and figure-generation scripts and edit prose. The design, prompts, evaluation protocol, and every reported estimate were specified and verified by the authors, who take full responsibility for all claims, numbers, and citations. The human audit grades were made by one author without AI assistance. The LLM relevance judges and the models under evaluation are part of the method and are described in Sections 3 and 5.

\bibliographystyle{ACM-Reference-Format}
\bibliography{references}

\clearpage
\appendix
\section{Scoring and calibration}
\label{app:scoring}

\begin{table}[H]
\centering\footnotesize
\begin{tabular*}{\columnwidth}{@{\extracolsep{\fill}}lrrr@{}}
\toprule
Isolated system & Original DL ECE & Ours & Difference \\
\midrule
Jev ans & 0.125 & 0.125 & 0.000 \\
Jev rel & 0.260 & 0.260 & 0.000 \\
Kev-8B ans & 0.154 & 0.154 & 0.000 \\
Kev-8B rel & 0.283 & 0.283 & 0.000 \\
Qwen3-8B ans & 0.231 & 0.231 & 0.000 \\
Qwen3-8B rel & 0.383 & 0.383 & 0.000 \\
Qwen3-Rr-8B & 0.257 & 0.257 & +0.001 \\
Kev-27B ans & 0.180 & 0.180 & 0.000 \\
Kev-27B rel & 0.262 & 0.262 & 0.000 \\
Untuned Qwen3.8-27B ans & 0.117 & 0.116 & $-$0.001 \\
Untuned Qwen3.8-27B rel & 0.166 & 0.165 & $-$0.001 \\
\bottomrule
\end{tabular*}

\caption{\textbf{Mean DL ECE agrees within .001.} The largest yearly gap is .004 (untuned 27B, ``relevant'', on DL21). Under ``answers'', Kev-8B's .154 is well below the reranker's .257. At 27B the untuned backbone beats Kev (.116 vs.\ .180).}
\label{tab:calrepro}
\end{table}
\begin{table*}[t]
\centering\footnotesize
\setlength{\tabcolsep}{4pt}
\begin{tabular*}{\textwidth}{@{\extracolsep{\fill}}lrrrrrrrr@{}}
\toprule
 & Decider & Jev & \multicolumn{2}{c}{Kev-27B} & \multicolumn{2}{c}{Untuned Qwen3.8-27B} & GLM-5.2 & Qwen3-Rr-8B \\
Collection & rel & ans & ans & rel & ans & rel & rel & \\
\midrule
DL19 & 0.918 & 0.888$^{\dagger}$ & 0.912 & 0.917 & 0.895$^{\dagger}$ & 0.898 & 0.890 & 0.891$^{\dagger}$ \\
DL20 & 0.900 & 0.891 & 0.894 & 0.895 & 0.896 & 0.893 & 0.887 & 0.889 \\
DL21 & 0.907 & 0.899 & 0.898 & 0.895$^{\dagger}$ & 0.901 & 0.897 & 0.884 & 0.878$^{\dagger}$ \\
DL22 & 0.858 & 0.858 & 0.848 & 0.852 & 0.838 & 0.832$^{\dagger}$ & 0.824$^{\dagger}$ & 0.856 \\
DL23 & 0.840 & 0.823 & 0.844 & 0.844 & 0.825 & 0.834 & 0.818 & 0.816 \\
TREC-COVID & 0.851 & 0.827$^{\dagger}$ & 0.852 & 0.864$^{\dagger}$ & 0.834 & 0.843 & 0.813$^{\dagger}$ & 0.827 \\
DBPedia & 0.840 & 0.796$^{\dagger}$ & 0.825$^{\dagger}$ & 0.836 & 0.802$^{\dagger}$ & 0.812$^{\dagger}$ & 0.789$^{\dagger}$ & 0.809$^{\dagger}$ \\
Touché v3 & 0.794 & 0.723 & 0.739 & 0.770 & 0.789 & 0.813 & 0.758 & 0.613$^{\dagger}$ \\
\addlinespace[2pt]
Mean $\Delta$ & -- & .025 & .012 & .005 & .016 & .011 & .031 & .041 \\
\quad 95\% CI & & [.015, .036] & [.005, .019] & [$-$.003, .012] & [.008, .024] & [.003, .018] & [.022, .040] & [.028, .055] \\
Mean $\Delta$ (no Touché) & -- & .019 & .006 & .002 & .018 & .015 & .030 & .021 \\
\midrule
nDCG@10 (10) & 59.75 & 56.86 & 58.72 & 59.77 & 56.40$^{*}$ & 57.36$^{*}$ & -- & 59.00 \\
nDCG@10 (no Touché) & 62.97 & 59.97 & 61.94 & 62.71 & 59.32$^{*}$ & 60.38$^{*}$ & -- & 61.10 \\
Native ECE (7) & 0.131 / 0.167 & 0.138 & 0.150 & 0.201 & 0.143 & 0.154 & 0.173 & 0.223 \\
\bottomrule
\end{tabular*}

\caption{\textbf{Kev-27B comes closest to Decider under ``relevant''.} Decider ``relevant'' minus each column as an equally weighted mean across collections, with 95\% intervals from 10,000 paired query draws stratified by collection. $\dagger$ marks differences after Holm correction over eight collections; $^*$ marks published nDCG@10. Native ECE lists answers/relevant when both are reported and excludes Touché.}
\label{tab:kev27}
\end{table*}

\paragraph{Calibration reproduction.} ECE averages the absolute difference between predicted and observed relevance rates in each bin, weighting by bin size. For passages scored in isolation, every unrounded mean DL ECE agrees within .001 (Table~\ref{tab:calrepro}). Scoring judged pairs jointly in the context of the full candidate list also reproduces the original means within .003. At 27B this reverses the comparison with the untuned backbone: Kev is less well calibrated in isolation and better calibrated jointly.

\paragraph{Equivalence of Kev-27B and its backbone.} Every interval in Table~\ref{tab:tost} excludes zero in Kev's favor but lies inside the preregistered $\pm$.015 margin, so the advantage is detectable and all six contrasts jointly meet the equivalence criterion. The joint test fails without pilot pairs and on the full set at an exploratory $\pm$.010 ($p=.53$). The margin has no measured threshold for user utility. Both 27B Qwen models are also equivalent to Decider ``relevant'' using expected grades; at $\pm$.010 only Kev passes. Granite fails through $\pm$.020. Table~\ref{tab:kev27} compares Decider with every other system by collection.

\begin{table}[H]
\centering\footnotesize
\begin{tabular*}{\columnwidth}{@{\extracolsep{\fill}}lrr@{}}
\toprule
Readout & AUC difference [90\% CI] & TOST $p$ \\
\midrule
Emitted grade & +.0080 [.0018, .0146] & .0420 \\
$E[g]$ & +.0064 [.0027, .0101] & .0001 \\
$P(g\geq 2)$ & +.0082 [.0049, .0115] & .0006 \\
Mean of 1 sample & +.0102 [.0074, .0130] & .0027 \\
Mean of 4 samples & +.0089 [.0055, .0124] & .0026 \\
Mean of 8 samples & +.0082 [.0048, .0117] & .0010 \\
\bottomrule
\end{tabular*}
\caption{\textbf{Within-query AUC differences on judged pairs.} We subtract untuned Qwen3.8-27B from Kev-27B. \planEone, filed before scoring, sets the $\pm$.015 margin at about half the pilot readout gain (.026--.030). All intervals lie inside the margin. Sampled rows integrate AUC over draws. Joint equivalence fails on the archived draws and without pilot pairs.}
\label{tab:tost}
\end{table}

\paragraph{Expected and realized draws.} The preregistration specified seeded sample means. We instead integrated each sample mean's AUC exactly over independent grade draws at temperature one, and documented that change together with the results, not before scoring. With realized draws, the archived single-sample contrast fails (TOST $p=.092$). Over the archived draw and 99 seeded realizations, equivalence holds in 40, 73 and 89 of 100 for one, four and eight samples, and jointly in 34. When the two models' draws are paired independently it holds jointly in 14.0\%.

\paragraph{Breaking ties with expected grades.} Ranking by emitted grade and using $E[g]$ only to break ties gains .049 [.041, .056] AUC for the untuned 27B model, .047 [.040, .054] for Kev-27B and .063 [.054, .071] for Granite. Reordering across emitted grades changes AUC by less than .001 in each. Grouping $E[g]$ into four quantile bins recovers only .009, .007 and .023. Table~\ref{tab:e1} normalizes nDCG@10 by the ideal over judged BM25 candidates. With the collection-level ideal the gains are 3.5, 3.8 and 4.1 points instead of 4.8, 5.0 and 5.5.

\paragraph{Calibration after Platt scaling.} In each of 30 splits we fit a logistic curve by Platt scaling \citep{platt1999probabilistic} on 100 labels from half the queries and evaluate on the other half. After scaling, Decider and the reranker differ in reliability by at most .004 on each collection. What separates them is chiefly Murphy resolution, the variation of observed rates across score groups about the overall rate. When we select Decider's lower-Brier wording in hindsight for each collection, resolution in 15 bins accounts for most of the Brier gains of .0075 to .0406, and four improvements pass Holm correction. To test held-out queries we fit the maps and select the wording on one labeled half, evaluate on the other and swap. Decider then has lower Brier and higher resolution on all seven collections. Mean Brier falls from .1418 to .1221 and mean resolution rises from .0611 to .0802.

\section{Unjudged passages, human audit and masking}
\label{app:holes}

\begin{table}[H]
\centering\footnotesize
\begin{tabular*}{\columnwidth}{@{\extracolsep{\fill}}lrr@{}}
\toprule
Fill method & Answers & Relevant \\
\midrule
Two-judge panel & 51 [42, 62] & 58 [47, 72] \\
Frontier majority & 66 [57, 77] & 74 [62, 88] \\
Membership placebo & 75.9 [63.3, 91.0] & 82.3 [67.8, 100.9] \\
Grade 1 for every hole & 67.3 & 71.0 \\
\midrule
\multicolumn{3}{@{}l}{Excluding Touché} \\
\addlinespace[2pt]
Two-judge panel & 33 [24, 43] & 39 [29, 53] \\
Frontier majority & 50 [40, 62] & 58 [46, 73] \\
Membership placebo & 70.0 [55.7, 89.1] & 74.8 [58.8, 97.4] \\
Grade 1 for every hole & 70.3 & 73.8 \\
\bottomrule
\end{tabular*}
\caption{\textbf{Share of Kev-8B's deficit closed (\%).} The deficit is the nDCG@10 gap to Qwen3-Reranker-8B. Brackets give pointwise 95\% CIs. The frontier majority is the median of the three frontier grades, including when all differ; holes without frontier votes keep the two-judge fill.}
\label{tab:closure}
\end{table}
\begin{table*}[!t]
\centering\small
\begin{tabular*}{\textwidth}{@{\extracolsep{\fill}}lrrr@{}}
\toprule
System and wording & Official [95\% CI] & Panel [95\% CI] & Placebo [95\% CI] \\
\midrule
Kev-27B ans & $-0.52$ [$-1.60$, $+0.55$] & $+3.23$ [$+2.19$, $+4.24$] & $+3.83$ [$+2.75$, $+4.93$] \\
Kev-27B rel & $+0.67$ [$-0.38$, $+1.74$] & $+4.29$ [$+3.32$, $+5.26$] & $+4.68$ [$+3.67$, $+5.69$] \\
Jev ans & $-2.66$ [$-3.92$, $-1.42$] & $+1.44$ [$+0.22$, $+2.55$] & $+2.39$ [$+1.14$, $+3.60$] \\
Jev rel & $+0.48$ [$-0.66$, $+1.63$] & $+3.15$ [$+2.07$, $+4.21$] & $+4.06$ [$+2.92$, $+5.21$] \\
\bottomrule
\end{tabular*}
\caption{\textbf{Panel fill reverses both ``answers'' point estimates.} Gaps to Qwen3-Reranker-8B in nDCG@10 points, averaged across the eight panel collections using Touché v3. Positive values favor the decision model.}
\label{tab:fill-larger}
\end{table*}
\begin{table*}[!t]
\centering\footnotesize
\setlength{\tabcolsep}{3pt}
\begin{tabular*}{\textwidth}{@{\extracolsep{\fill}}lrrrrrr@{}}
\toprule
 & & \multicolumn{5}{c}{Decider ``rel'' $-$ Qwen3-Rr-8B, nDCG@10} \\
\cmidrule(lr){3-7}
 & & & \multicolumn{3}{c}{change vs.\ official} & \\
\cmidrule(lr){4-6}
 & union holes & official & grade 1 & base-rate placebo & panel fill [95\% CI] & panel $-$ placebo [95\% CI] \\
\midrule
DL19 & 66 & +0.5 & +0.7 & +1.2 & +0.9 [$-$0.3, +2.2] & $-$0.3 [$-$0.9, +0.1] \\
DL20 & 69 & +5.1 & +0.8 & +1.4 & +0.7$^{*}$ [+0.1, +1.4] & $-$0.7 [$-$1.8, +0.1] \\
DL21 & 47 & +4.6 & +0.3 & +0.9 & +0.5 [$-$1.1, +2.0] & $-$0.4 [$-$0.82, +0.01] \\
DL22 & 116 & +1.5 & +1.8 & +1.9 & +1.7$^{*}$ [+0.9, +2.4] & $-$0.3 [$-$0.7, +0.1] \\
DL23 & 318 & +2.2 & +1.3 & +2.1 & +1.5 [+0.1, +2.9] & $-$0.6 [$-$1.6, +0.4] \\
TREC-COVID & 81 & $-$0.2 & +1.7 & +2.7 & +2.6$^{*}$ [+0.9, +4.7] & $-$0.1 [$-$0.6, +0.1] \\
DBPedia & 4,301 & +1.3 & +3.2 & +5.1 & +2.7$^{*}$ [+1.6, +3.7] & $-$2.5$^{*}$ [$-$3.5, $-$1.4] \\
Touché v3 & 515 & $-$10.2 & +9.3 & +18.7 & +19.9$^{*}$ [+14.7, +25.3] & +1.2 [$-$0.5, +2.9] \\
\bottomrule
\end{tabular*}

\caption{\textbf{Changes in Decider's margin after completion.} All eight shifts favor Decider. Panel columns use expected grades and intervals from 10,000 query refits. Five shifts and the DBPedia panel--placebo difference pass Holm correction (stars). Drawing grades from each group's distribution leaves four significant shifts, as DL20 drops out.}
\label{tab:fill}
\end{table*}

\paragraph{Two-judge panel.} On 1,000 DL pairs stratified by grade, binary agreement with NIST was $\kappa=.64$ for GPT-6.1-terra and $.60$ for Haiku. Haiku trailed Sonnet by .04 at lower cost. Kev-8B has about 1.7 times as many holes as the reranker on the eight collections. Including NFCorpus and SciFact lowers the ratio to 1.2, because most top-ten passages of every system are unjudged there.

\paragraph{Frontier majority.} We had Claude Opus 4.6, GPT-6 Sol and Gemini 4 Carbon grade 6,215 holes with UMBRELA. Their majority had binary $\kappa=.50$ on 2,000 masked NIST controls. The primary contrast in the plan, binary $\kappa$ on Kev minus other controls, was $-$.033 [$-$.115, +.054], which does not establish equivalence within $\pm$.10. The majority closed 66\% and 74\% of the gaps, more than the calibrated two-judge fill but less than the placebo (Table~\ref{tab:closure}). On TREC-COVID, DBPedia and Touché it rates 76--100\% of officially nonrelevant passages relevant.

\paragraph{Other systems.} At 0.6B and 4B the panel closed a fifth to a quarter of Kev's gaps and only 15--19\% without Touché. Every completion preserved the original ordering below 8B. For Kev-27B and Jev the panel reversed both ``answers'' point estimates against the reranker and widened both ``relevant'' leads. The placebo moved all four margins further toward the decision model (Table~\ref{tab:fill-larger}). All eight of Decider's collection margins move toward Decider under panel completion (Table~\ref{tab:fill}), by +3.8 points on average and +1.5 without Touché. The placebo moves them by +4.3. For prompted Qwen3-8B chat the panel closes 60\% and 85\% of the deficits. With one shared calibration and ideal, its shift is not detectably larger than Kev's: +0.48 [$-$0.24, +1.23] (``answers'') and +0.57 [$-$0.12, +1.28] (``relevant''). Without Touché the ``answers'' difference is +0.79 [0.33, 1.24].

\paragraph{Audit frame.} Audited holes by collection, grades 0/1/2/3: DBPedia 104 (38/36/29/1), Touché 15 (0/1/2/12), TREC-COVID 11 (0/5/6/0), DL19--23 70 (16/32/19/3). The sampling frame excluded the 50 keys of an earlier pilot audit, leaving 8,815 of 8,855 holes. Of the 111 nonempty strata, 99 hold one draw. On the \HumanAuditControls{} DL controls the ratio of total author gain to NIST gain was \auditci{ControlsANistCreditRatio}. The author also graded 30 officially judged BEIR passages, with collection and official grade hidden. The clipped grade matched the official one on 16, exceeded it on 13 and fell below it on one ($\kappa=.26$).

\paragraph{Audit estimator.}
\label{app:audit-estimator}
We assume that grades transfer from audited to unaudited holes within each collection and panel grade. Every hole receives the inverse-inclusion-weighted mean audit gain of its group, or the collection mean if the group has no audited hole. Outside DL we clip grades to the BEIR scale $(0,1,2,2)$. A passage retrieved by both systems receives one gain, and both systems share one completed IDCG@10. We average gaps within collections and weight collections equally. In each paired query draw we recompute the group means and keep the full-audit mean for any group absent from the draw. The intervals therefore condition on one assessor and the fitted groups. The ``Stratified'' columns of Table~\ref{tab:human-audit} group holes by collection, membership and rank band instead.

Common gain closes 81.22\% [70.06, 95.68] and 87.11\% [73.36, 105.27] of the gaps on eight collections, and 65.97\% [53.66, 83.55] and 73.62\% [58.68, 95.72] without Touché. The audit plan specified a different estimator, which scales each system's panel gains by its own human-to-panel ratio. We adopted common gain after grading because the planned estimator can give a shared passage two different gains. It also assigns gains above the collection maximum. Uncapped it closes 98\% and 101\%; capped at the maximum it closes 79\% and 84\%, close to common gain.

\paragraph{Sensitivity of the audit estimate.} Touché and DBPedia account for 60\% and 58\% of the reductions. On Touché, fourteen of the 15 audited holes received the maximum clipped gain, and the ``answers'' deficit went from +22.1 to $-$3.2 points. Table~\ref{tab:scale} varies the conversion from four grades to three, holding everything else fixed. The panel-derived rows map each grade to the mean official gain of passages with that panel grade in the same collection. The assessor-calibrated rows use the 30 BEIR controls. Without Touché and DBPedia, closure stays between 50\% and 61\%. If we give no credit to groups with fewer than two audited holes, 71\% and 73\% of the gaps still close on eight collections. If we retain only half of all audit credit, 41.3\% and 44.5\% close.

\begin{table}[H]
\centering\footnotesize
\begin{tabular*}{\columnwidth}{@{\extracolsep{\fill}}lrrrrrr@{}}
\toprule
 & \multicolumn{2}{c}{Eight} & \multicolumn{2}{c}{No Touché} & \multicolumn{2}{c}{No Touché, DBP.} \\
\cmidrule(lr){2-3}\cmidrule(lr){4-5}\cmidrule(lr){6-7}
Conversion or estimator & Ans & Rel & Ans & Rel & Ans & Rel \\
\midrule
Clip 0,1,2,2 (primary) & 81 & 87 & 66 & 74 & 56 & 61 \\
Panel-derived calibration & 70 & 75 & 54 & 61 & 54 & 59 \\
Panel-derived, half-up rounding & 67 & 72 & 53 & 59 & 53 & 59 \\
Assessor-calibrated, pooled & 66 & 72 & 58 & 65 & 53 & 58 \\
Assessor-calibrated, per coll. & 64 & 71 & 58 & 65 & 53 & 58 \\
Linear 0,$\frac23$,$\frac43$,2 & 74 & 80 & 58 & 65 & 53 & 59 \\
Strict 0,0,1,2 & 64 & 69 & 46 & 52 & 50 & 56 \\
DL collections only & 56 & 59 & -- & -- & -- & -- \\
Collection mean, no panel strata & 89 & 92 & 77 & 80 & -- & -- \\
\bottomrule
\end{tabular*}
\caption{\textbf{Share of the Kev-8B gap closed (\%) under alternative grade conversions and estimators.} Point estimates.}
\label{tab:scale}
\end{table}

\paragraph{Could the audit favor Kev?} For ``answers'' the design-weighted residuals from the group means are +.03 on the 44 Kev-only holes and $-$.02 on the 28 reranker-only holes. The difference of +.05 [$-$.18, +.30] runs in the opposite direction, but the diagnostic is weak. Table~\ref{tab:diffcredit} adds a grade offset to the exclusive holes of each system. Even giving Kev-only holes .25 grade less and reranker-only holes .25 more leaves both gaps more than half closed. The panel's advantage over the placebo in predicting the author's grades comes mainly from reranker-only holes: panel minus placebo MSE is $-$.412 [$-$.673, $-$.173] and $-$.352 [$-$.608, $-$.129] there, against $-$.038 [$-$.271, +.192] and $-$.104 [$-$.369, +.147] on Kev-only holes.

\begin{table}[H]
\centering\footnotesize
\begin{tabular*}{\columnwidth}{@{\extracolsep{\fill}}rrrrrr@{}}
\toprule
Kev-only & Rer.-only & \multicolumn{2}{c}{Eight} & \multicolumn{2}{c}{Excl.\ Touché} \\
offset & offset & Ans. & Rel. & Ans. & Rel. \\
\midrule
0 & 0 & 81 & 87 & 66 & 74 \\
$-$.25 & 0 & 60 & 63 & 45 & 50 \\
$-$.25 & +.25 & 53 & 55 & 36 & 41 \\
$-$.50 & 0 & 38 & 40 & 24 & 28 \\
$-$.50 & +.50 & 27 & 27 & 9 & 11 \\
+.25 & $-$.25 & 108 & 117 & 98 & 107 \\
\bottomrule
\end{tabular*}
\caption{\textbf{Share of the gap closed (\%) under differential credit.} Offsets in grade units added to the common gain of exclusive holes. Values above 100 are reversals.}
\label{tab:diffcredit}
\end{table}

\paragraph{Exclusive-passage masks.} We hide officially judged passages that are in exactly one of the two top tens and have panel grades. The number hidden follows each side's real hole counts per query, up to half of that side's judged exclusive passages in a collection, and preserves the real ratio between the sides. Within a query we draw passages with weight equal to their fitted odds of being a hole, $p/(1-p)$, clipped. The logistic model uses rank, BM25 position and how many of four other lists retrieve the passage. Some real holes sit on queries with no such passage to hide: 28.0\% of Kev-only and 9.8\% of reranker-only holes under ``answers'', and 24.7\% and 10.4\% under ``relevant''. We refit both calibrations without the masked labels on the other query fold, draw 100 masks per collection and recompute the ideal from each completed label set. Real holes stay unjudged throughout.

Masking moves the true gap by 2.01 and 1.98 points. The panel's signed error is +0.04 [$-$0.21, 0.29] and +0.08 [$-$0.20, 0.39] and the placebo's +0.76 [0.44, 1.09] and +0.82 [0.48, 1.19], positive toward Kev-8B. MSE on masked passages is .63 for the panel under both wordings and .98 and 1.01 for the placebo. The panel erred less in 638 of 800 collection-mask combinations, though not on DL23. Masks spread uniformly over judged passages show no detectable difference in absolute error. Masks capped separately per side keep the placebo further toward Kev but leave the accuracy difference inconclusive. Masked passages remain more relevant than real holes by panel grade, so the masks rank the two fills without fixing their level on real holes.

\paragraph{Masks for other system pairs.} We repeat the design for ten further comparisons with Qwen3-Reranker-8B. Panel and placebo recover 112/150\% and 107/135\% of the true correction for prompted Qwen3-8B, 110/151\% and 104/136\% for Decider, 96/133\% and 90/122\% for Kev-27B, 107/133\% and 91/117\% for Jev, 114/123\% for BM25 and 100/65\% for bge. Placebo minus panel absolute error is positive in all ten and its interval excludes zero in five. The pairs share the reranker, calibration pool and judgments, so they are not independent replications.

\paragraph{Direct judge grades.} Using the two judges' mean grade as the gain without calibration, capped at 2 outside DL, closes 82.15\% [71.84, 94.72] and 89.60\% [76.76, 105.88] of the gaps. Its MSE against the author's grades is .197 and .192, against .493 and .443 for the panel. On the primary masks its signed gap error is +1.392 and +1.383 points and its MSE .960 and .959. The fill that predicts audited grades best thus overshoots the hidden official correction most.

\paragraph{Touché judgment sets.} The Anserini/BEIR-v1 qrels keep only positives (932 pairs). The zero-inclusive BEIR file has 2,214 pairs. Touché v3 \citep{thakur2024touche} removed very short arguments from the corpus, retained 1,785 original judgments with identical grades, dropped 429 and added 1,064. We apply v3 judgments to the original, unfiltered candidate lists. None of the 15 audited Touché holes is judged in either set. On exclusive passages that v3 assessors later judged, mean grades were 1.43--1.53 against the 1.89--1.90 our audit would transfer.

\paragraph{Later human judgments.} We compared each collection's original judgments with a later file: Touché v3 against the zero-inclusive BEIR file, the Rank1 team's DL19 file against NIST's, NIST's expanded DL21 file against the final track judgments, and TREC-COVID rounds 4.5--5 against rounds 0.5--4, for documents already in the round 4 release. We added only the newly judged pairs (Table~\ref{tab:overlap}), left every other hole at zero and fitted both fills to the original judgments. We wrote the plan after counting the overlap and after an earlier Touché check, so the analysis is exploratory.

\begin{table*}[!t]
\centering\footnotesize
\begin{tabular*}{\textwidth}{@{\extracolsep{\fill}}llrrrrrrrr@{}}
\toprule
& & \multicolumn{3}{c}{Newly judged / holes} & Queries & \multicolumn{4}{c}{Predicted minus observed change in gap} \\
\cmidrule(lr){3-5}\cmidrule(lr){6-6}\cmidrule(l){7-10}
Collection & Wording & Kev only & Reranker only & Both & K/R/both & Raw & Panel & Placebo & Grade 1 \\
\midrule
Touché & answers & 47/258 & 104/193 & 57/108 & 29/43/36 & +1.78 [$-$0.30, +3.98] & +1.28 [$-$1.00, +3.77] & +0.40 [$-$2.17, +3.10] & $-$2.22 [$-$4.45, $-$0.01] \\
Touché & relevant & 59/242 & 93/177 & 68/124 & 35/43/39 & +1.32 [$-$0.85, +3.57] & +0.46 [$-$2.34, +3.36] & $-$0.68 [$-$3.69, +2.56] & $-$1.15 [$-$3.86, +1.67] \\
DL19 & answers & 1/47 & 2/16 & 0/3 & 1/2/0 & +0.13 [+0.00, +0.34] & +0.05 [$-$0.07, +0.15] & +0.02 [$-$0.10, +0.15] & $-$0.06 [$-$0.17, +0.00] \\
DL19 & relevant & 0/32 & 2/16 & 0/3 & 0/2/0 & +0.07 [+0.00, +0.22] & $-$0.04 [$-$0.29, +0.10] & $-$0.08 [$-$0.38, +0.12] & $-$0.18 [$-$0.54, +0.00] \\
DL21 & answers & 19/50 & 4/10 & 2/5 & 14/4/1 & $-$0.26 [$-$0.74, +0.16] & +0.23 [$-$0.37, +0.88] & $-$0.19 [$-$0.86, +0.49] & +0.32 [$-$0.38, +1.12] \\
DL21 & relevant & 19/51 & 4/10 & 2/5 & 14/4/1 & $-$0.20 [$-$0.72, +0.26] & +0.36 [$-$0.30, +1.01] & $-$0.08 [$-$0.93, +0.74] & +0.45 [$-$0.41, +1.39] \\
TREC-COVID & answers & 20/111 & 9/69 & 2/58 & 13/8/1 & $-$0.65 [$-$2.03, +0.45] & $-$0.46 [$-$1.68, +0.50] & $-$0.58 [$-$1.99, +0.54] & $-$0.12 [$-$1.19, +0.85] \\
TREC-COVID & relevant & 16/100 & 8/72 & 3/55 & 10/7/2 & $-$0.32 [$-$1.54, +0.61] & $-$0.28 [$-$1.35, +0.51] & $-$0.30 [$-$1.70, +0.72] & +0.07 [$-$0.91, +0.96] \\
\bottomrule
\end{tabular*}
\caption{\textbf{Coverage of later judgments and error in the predicted change.} Positive errors favor the reranker. Brackets give 95\% intervals in nDCG@10 points.}
\label{tab:overlap}
\end{table*}

Mean squared error for raw judges, panel and placebo is .59/.44/.53 on Touché under both wordings. Placebo minus panel is +.09 [.01, .17] and +.09 [.02, .18]. The calibrated panel thus predicts Touché's later assessors better than the raw judges do, the reverse of the author audit. For absolute gap error, placebo minus panel is $-$0.88 [$-$1.83, +1.51] and +0.22 [$-$1.76, +2.13]. Our plan makes no claim about the better fill when either system has fewer than ten newly judged exclusive passages, which leaves only Touché.

\paragraph{Public runs.} We collected runs from TREC DL participants, Reranker-as-Judge, RankLLM, DynamicRLT, ADORE and Touché submissions, and compare all pairs within a collection. Counts therefore grow quadratically with runs, and the same runs recur. The census uses original 2020 Touché judgments and transfers v3 audit gains. Outside Touché, 43,232 pairs are strictly ordered officially. Under the fixed ideal 2,910 reverse and 4,950 become ties; under the refit ideal 2,745 and 4,950. Every induced tie is on SciFact, where all positive judgments have gain 1 and the fill gives every hole the same gain. DBPedia contributes 1,548 of the 2,910 reversals. At half credit, 4.2\% outside Touché reverse. For example, Rank1-7B trails monoT5-3B \citep{meng2026rerankersjudges} by 7.8 and 8.7 points on DL21 and DL23 but leads by 2.2 and 3.8 with full audit credit. A disadvantage of .47 and .51 grades on its exclusive holes would erase those leads.

\section{First-stage and iterative retrieval}
\label{app:retriever}

\paragraph{First-stage retrieval.} SPLADE++ \citep{formal2022splade} and RepLLaMA \citep{ma2024repllama} retrieve 64--71\% of their top 100 from outside the BM25 pool on DL19--20. The preregistered DL19--20 contrasts showed no interaction between first stage and model for Kev-8B or Decider with SPLADE, RepLLaMA or BM25--dense fusion, under official scoring or panel fill. For Kev-8B under panel fill they are $-$0.61 [$-$3.14, +1.83], +0.93 [$-$1.90, +3.68] and $-$0.41 [$-$2.73, +1.77]. The precision rule then added DL21--22. Over DL19--22, switching to SPLADE improves the decision models' margins by 1.9--2.8 points under panel fill, an effect the plan classifies as fill-induced because official scoring barely moves. With one calibration and ideal shared by both retrievers, Kev-8B's shift loses interval support (+1.75 [$-$0.18, +3.73]). Kev-27B's remains positive with common audit gains, at +1.90 [0.33, 3.56] and +2.09 [0.59, 3.64].

We departed from the plan in several ways. We imputed the audit's common gains directly instead of applying a human-to-panel ratio. The BEIR fill covers a smaller union of systems than planned. We ran the membership-conditioned panel check for SPLADE only. We did not produce per-year estimates or grade distributions for the new holes. On NFCorpus, 13 holes on which the second judge failed carry the first judge's grade for both. On DL21--22 some passages differ in text between the BM25 and SPLADE files, and we did not count how many new pairs this affects.

\paragraph{Iterative retrieval.} Graph-adaptive reranking \citep{macavaney2022gar} lets each scorer pull BM25 neighbors of its top passages into a 100-passage budget on DL19--20. The preregistered interaction, Decider's margin over Qwen3-Reranker-8B with each system in its own guided pool minus that margin in a shared monoT5 pool, is $-$1.2 [$-$2.1, $-$0.3]. Kev-8B's is not detectable ($-$0.4 [$-$1.6, 1.0]). For multi-hop retrieval we expand BM25 candidates over 245 MuSiQue questions in the IRCoT corpus \citep{trivedi2023ircot} and count questions whose gold paragraphs are all found within 100 scored passages. Decider and the reranker differ by $-$0.4 points [$-$3.3, 2.5], and by +0.2 [$-$1.4, 2.0] on 500 HotpotQA questions \citep{yang2018hotpotqa}.

\section{Evidence prompts and answer generation}
\label{app:evidence}

\paragraph{Prompts.} We asked Decider ``Is the document relevant to the question? Relevant means it answers the question or contains information that directly addresses it.'' The alternative was ``Is the document needed to answer the question? Needed means it states a fact required to answer it, including an intermediate fact such as the identity of an entity the question refers to indirectly.'' The reranker received ``Given a multi-hop question, retrieve passages needed to answer it, including passages that state an intermediate fact''.

\paragraph{MuSiQue.} Each sample has 300 two-hop and 200 three-hop questions and the rest four-hop. For the held-out sample we excluded all previously used questions, required 20 paragraphs and shuffled within hop count. Decider's recall@5 is 73.2 [69.7, 76.5] with ``needed'', 58.7 [54.8, 62.7] with ``relevant'' and 64.7 [60.8, 68.5] for the instructed reranker, giving gains of +14.5 [11.2, 17.8] and +8.5 [4.7, 12.3]. MuSiQue composes questions from single-hop constituents. Of the 600 held-out questions, 176 share none with a development question. On those, ``needed'' beats ``relevant'' by +11.36 points [5.68, 17.05] and the instructed reranker by +11.36 [5.11, 17.61]. On the 596 development questions, Kev-27B ``needed'' trails Decider ``needed'' by 3.19 points [$-$0.34, 6.54] and leads the instructed reranker by 9.06 [5.54, 12.75], while its own wording change is +0.34 [$-$1.85, +2.52].

\paragraph{MultiHop-RAG\@.} We test the same wording change on 600 questions \citep{tang2024multihoprag}, in equal numbers of inference, comparison and temporal questions, after excluding 301 null questions and 528 with unmapped evidence. BM25 distractors bring each candidate set to 20 chunks. ``Needed'' lifts complete-chain recall for all three models (Table~\ref{tab:e2}). Decider ties the instructed reranker at 43.7\%. Its gain is +12.0 points on inference, +2.5 on comparison and $-$1.0 on temporal questions.

\begin{table}[ht]
\centering\footnotesize
\begin{tabular*}{\columnwidth}{@{\extracolsep{\fill}}lr@{}}
\toprule
Contrast & Gain [95\% CI] \\
\midrule
Untuned Qwen3.8-27B, need $-$ rel & +7.2 [4.3, 10.0] \\
Kev-27B, need $-$ rel & +2.8 [0.5, 5.2] \\
Decider, need $-$ rel & +4.5 [1.7, 7.5] \\
Decider need $-$ instructed reranker & 0.0 [$-$3.7, +3.8] \\
\bottomrule
\end{tabular*}
\caption{\textbf{MultiHop-RAG.} Paired complete-chain recall@5 gains in percentage points. The two open-model wording contrasts' test decisions are Holm-corrected as a family (intervals are pointwise)\planEtwo.}
\label{tab:e2}
\end{table}

\paragraph{Answer generation.} On the 600 held-out MuSiQue questions, each generator received the top five passages. Switching from ``relevant'' to ``needed'' increases answer F1 by 3.57 points [0.78, 6.38] with GPT-6 Sol, which we added after the Qwen results, and 0.53 [$-1.67$, 2.75] with Qwen3-30B-A3B-Instruct-2507. The paired difference between gains is 3.03 [$-0.35$, 6.38], so the evidence for a generator difference is inconclusive. The two generators also used different decoding settings and output caps. Against the instructed reranker the gains are 5.49 [2.53, 8.47] and 0.96 [$-1.42$, 3.40].

\section{Reproduction details}
\label{app:claims}

\begin{table*}[!t]
\centering\footnotesize
\begin{tabular}{@{}>{\raggedright\arraybackslash}p{.222\textwidth}>{\raggedright\arraybackslash}p{.436\textwidth}>{\raggedright\arraybackslash}p{.294\textwidth}@{}}
\toprule
Original finding & Our evidence & Status \\
\midrule
Reranker beats decision model below 27B & Independent isolated reruns at 8B, ten collections; reranker leads on every collection & Reproduced at 8B \\
\addlinespace[3pt]
Calibration advantage depends on wording & 8B DL ECE: Kev .154 (``answers'') and .283 (``relevant'') vs.\ reranker .257 & Reproduced at 8B \\
\addlinespace[3pt]
Decision training adds little over the untuned backbone through 9B & 8B only: Kev-8B vs.\ prompted Qwen3-8B chat, 51.1 vs.\ 50.8 (``answers''), 52.7 vs.\ 52.9 (``relevant''); the original 0.6B--9B matrix not rerun (our 0.6B and 4B pool-fill runs are an extension); against its matched pretrained base under one readout, Kev-8B gains .037 [.026, .048] within-query AUC & Comparator result reproduced at 8B; the training interpretation is qualified by the matched-base gain; other sizes not reproduced \\
\addlinespace[3pt]
Per-collection nDCG@10 & Within one point under both wordings on DL19--23, NFCorpus, SciFact; Touché lower (formatter, cut); Kev-8B ``answers'' COVID $-$3.1; ``relevant'' Kev-8B DBPedia $-$1.1, Jev Touché $-$5.5 (Table~\ref{tab:reprorel}) & Within one point on eight collections under each wording and seven under both (``answers'' misses COVID, ``relevant'' DBPedia, both Touché); systematic Touché shortfall (formatter, cut); COVID and two ``relevant'' rows not reproduced \\
\addlinespace[3pt]
Ours-27B ties joint Kev-27B & Released runs: 59.56 vs.\ 60.09, Holm-significant on 1 of 10; isolated Kev-27B rerun 58.72 vs.\ published 59.05 & Original point estimates and significance decisions recovered from released runs (the original tested differences, not equivalence); weights unavailable \\
\addlinespace[3pt]
Isolated calibration (DL ECE) & Kev-8B .154/.154, reranker .257/.257, Kev-27B .180/.180, untuned 27B .117/.116 (published/ours) & Reproduced within .001 \\
\addlinespace[3pt]
Joint calibration (DL ECE) & Native joint scores on judged DL pairs, full top-100 context, original/ours: ``answers'' .113/.110 (8B), .076/.076 (27B); ``relevant'' .243/.246 (8B), .156/.156 (27B); 27B reversal recovered; jointly scored Kev-8B beats the reranker (.257) under both wordings & Reproduced on judged pairs \\
\addlinespace[3pt]
Calibration does not offset weaker ranking under fixed-threshold retrieval & Threshold experiment not rerun; we report judged-pair Brier after Platt scaling instead & Untested \\
\bottomrule
\end{tabular}
\caption{\textbf{Original claims and our evidence.} ``Reproduced'' means an independent rerun; ``recovered'' means verified from the original's released runs.}
\label{tab:claims}
\end{table*}

\paragraph{Plans and gates.} Table~\ref{tab:claims} sets the original claims against our evidence. We recorded the MultiHop-RAG and expected-grade plans before scoring, along with the parity and judged-pair training rules. DL19 and DL20 were the reproduction gates, with a $\pm$1.5-point tolerance on published isolated nDCG@10. All gate runs passed; the largest difference is 0.69 points (Jev, DL20). Before scoring, a self-test compared our Kev-27B probabilities with the original code path on 128 records. It exceeded the tolerances of .010 for the maximum difference and .003 for the 99th percentile, at .0117 and .0098. We widened them to .025 and .015 and kept the 1\% ranking-inversion gate, and Kev-27B then passed both gates. In the judged-pair training test, two Kev-27B wins fall short of the five Holm-significant wins in eight collections that the plan required.

\begin{table}[H]
\centering\footnotesize
\captionsetup{justification=raggedright,singlelinecheck=false}
\begin{tabular*}{\columnwidth}{@{\extracolsep{\fill}}lrrrr@{}}
\toprule
 & \multicolumn{2}{c}{Jev ``relevant''} & \multicolumn{2}{c}{Kev-8B ``relevant''} \\
\cmidrule(lr){2-3}\cmidrule(lr){4-5}
Collection & Original & $\Delta$ & Original & $\Delta$ \\
\midrule
DL19 & 72.57 & +0.06 & 71.16 & +0.19 \\
DL20 & 70.88 & $-$0.54 & 62.11 & +0.34 \\
DL21 & 70.31 & $-$0.41 & 61.38 & $-$0.15 \\
DL22 & 48.30 & +0.27 & 38.57 & +0.02 \\
DL23 & 44.74 & +0.51 & 37.62 & +0.08 \\
TREC-COVID & 85.05 & $-$0.33 & 80.81 & $-$0.19 \\
NFCorpus & 38.25 & $-$0.11 & 35.17 & $-$0.06 \\
SciFact & 79.71 & $-$0.19 & 73.90 & +0.54 \\
Touché & 40.35 & $-$5.48 & 26.51 & +0.07 \\
DBPedia & 44.80 & $-$0.48 & 40.01 & $-$1.11 \\
\bottomrule
\end{tabular*}
\caption{\textbf{Reproduction of the ``relevant'' wording} (nDCG@10, ours minus original). With the original formatter and no cut, Jev ``relevant'' on Touché reaches 39.17.}
\label{tab:reprorel}
\end{table}

\paragraph{Score precision and hosted versions.} Table~\ref{tab:repro} ranks Kev by float32 probabilities with BM25 order breaking ties, to match the original's score precision. Restoring the original $10^{-6}$ position penalty changes scores by at most 0.13 points. Archived responses identify \texttt{pplx-decider-v1.2-20261016} and \texttt{jev-1.13-20260917}. We send one passage per request, because batching five in BM25 order lowered Decider's DL20 nDCG@10 by 3.5 points.

\paragraph{Truncation and unexplained gaps.} Our 512-token limit shortens 61\% of Touché passages. Removing it recovers 1.7 points for the reranker. Table~\ref{tab:reprorel} covers the ``relevant'' wording. With uncut text and the original newline between title and body, Jev ``answers'' reaches 32.3 against the reported 31.3, and Jev ``relevant'' recovers 4.3 points of a 5.5-point shortfall. On TREC-COVID, Kev-8B ``answers'' falls 3.1 points short (Table~\ref{tab:repro}), and neither uncut text nor fp32 scoring changes that by more than 0.25 points. We could not account for this shortfall or for discrepancies in the reranker's ECE on TREC-COVID and DBPedia. The original runs released aggregate results only, so we could not verify candidate identifiers and order against them.

\paragraph{Training data.} The original reports MS MARCO training for the rerankers, and MS MARCO underlies the DL collections. It reports that Kev's training data contain neither MS MARCO nor BEIR; the pinned Kev-27B model card lists HotpotQA among 24 capped public training sets, with n-gram contamination screening against its own evaluation suites. Jev's training data are undisclosed. Decider's model card \citep{perplexity2026decider} says that it was trained on the training splits of several benchmarks, tasksource and other decision data, without a full list. Either model's data could overlap with our benchmarks.

\paragraph{Public Jev benchmarks.} Two public archives compare hosted Jev with Qwen3-Reranker-4B; neither holds the backbone fixed. We reproduced graded Jev's 3.22-point average lead on the eight datasets of \citet{belbati2026jev}. Two BRIGHT subsets account for 87\% of it. On the remaining six the lead is 0.57 points $[-0.22,1.37]$. On the same 200 queries from \citet{christopoulos2026system}, both archives favor Jev numerically, but both intervals include zero.

\paragraph{Query kinds.} In an exploratory comparison, Decider ``relevant'' leads Qwen3-Reranker-8B by similar margins on DL questions and DL keyword queries (difference $-$0.31 [$-$3.43, +2.90]). On DBPedia its lead comes from list queries (+3.46 [1.46, 5.55]), not keyword queries ($-$0.40 [$-$2.28, +1.51]).
\end{document}